\pdfoutput=1
\documentclass[11pt,a4paper]{article}

\usepackage[T1]{fontenc}
\usepackage[utf8]{inputenc}
\usepackage{lmodern}
\usepackage{microtype}
\usepackage[a4paper,margin=2.5cm]{geometry}
\usepackage{amsmath,amssymb,amsthm,mathtools}
\usepackage{enumitem}
\usepackage[numbers,sort&compress]{natbib}
\usepackage{booktabs}
\usepackage{xcolor}
\usepackage{graphicx}
\usepackage[colorlinks=true,linkcolor=blue!50!black,citecolor=blue!50!black,urlcolor=blue!50!black]{hyperref}
\hypersetup{%
  pdftitle={Stabilization of Solitons by Gain and Loss in an Extended PT-Symmetric Massive Thirring Model},
  pdfauthor={Fernando Carre\~{n}o-Navas}%
}

\setlist{itemsep=4pt, parsep=2pt, topsep=6pt}

\AtBeginDocument{%
  \setlength{\abovedisplayskip}{9pt plus 2pt minus 2pt}%
  \setlength{\belowdisplayskip}{9pt plus 2pt minus 2pt}%
}

\newtheoremstyle{spacedplain}
  {10pt}{10pt}{\itshape}{}{\bfseries}{.}{0.5em}{}
\newtheoremstyle{spacedremark}
  {10pt}{10pt}{\normalfont}{}{\itshape}{.}{0.5em}{}

\theoremstyle{spacedplain}
\newtheorem{theorem}{Theorem}[section]
\newtheorem{proposition}[theorem]{Proposition}
\newtheorem{lemma}[theorem]{Lemma}

\theoremstyle{spacedremark}
\newtheorem{remark}[theorem]{Remark}

\numberwithin{equation}{section}

\title{Stabilization of Solitons by Gain and Loss\\
in an Extended $\mathcal{PT}$-Symmetric Massive Thirring Model}
\author{%
  Fernando Carre\~{n}o-Navas$^{1,2}$\\[8pt]
  \small $^{1}$\,IMUS, Universidad de Sevilla, 41012, Sevilla, Spain\\
  \small $^{2}$\,Departamento de An\'{a}lisis Matem\'{a}tico, Universidad de Sevilla,\\
  \small c/Tarfia s/n, 41012, Sevilla, Spain\\[4pt]
  \small E-mail: \href{mailto:fcarreno@us.es}{\texttt{fcarreno@us.es}}%
}
\date{}

\begin{document}

\maketitle

\begin{abstract}
We investigate the existence and spectral stability of solitons in an extended massive Thirring model with nonlinearity exponent $\kappa>0$ and $\mathcal{PT}$-symmetric gain and loss of strength $\Gamma$. Although the model is known to be integrable only for $\kappa=1$, it conserves a weighted charge for all values of $\kappa$ and $\Gamma$, which allows us to derive its exponentially localized solitons in closed form. When $\Gamma\neq 0$, the operator obtained by linearization about these solitons is not self-adjoint, and the stability criteria known for conservative Dirac models do not apply. We show that this operator satisfies a weighted intertwining identity that determines the kernel of its adjoint explicitly, and from this kernel we derive a generalized Vakhitov--Kolokolov criterion. The criterion consists of the classical condition on the slope of the charge and of a second condition, associated with Lorentz covariance, which replaces the zero-energy condition of conservative models. The corresponding threshold frequencies scale with the width of the spectral gap, and therefore gain and loss do not change their relative position within it. Since the criterion does not detect oscillatory instabilities, we study them numerically by means of the Evans function. For every exponent $\kappa\neq 1$ considered, they form a main band of unstable frequencies. This band persists under gain and loss for $\kappa<1$, whereas for $\kappa\gtrsim 1.115$ it disappears above a threshold value of $\Gamma$. Gain and loss can thus stabilize solitons that are unstable in the conservative model, in contrast with the $\mathcal{PT}$-symmetric Gross--Neveu model, in which they reduce the stability domain.
\end{abstract}


%%--------------------------------------------------------------------
\section{Introduction}
\label{sec:intro}
%%--------------------------------------------------------------------

Solitary waves of $(1+1)$-dimensional nonlinear Dirac equations appear in the study of integrable systems, in nonlinear optics, and in relativistic field theory. The standard models with cubic self-interactions are Lorentz-invariant spinor equations based on the vector interaction of Thirring~\cite{Thirring1958} and the scalar interactions of Soler~\cite{Soler1970} and Gross and Neveu~\cite{GrossNeveu1974}. In $1+1$ dimensions, exact localized solitons for the massive Thirring model (MTM) and for the scalar models were obtained in Ref.~\cite{LeeKuoGavrielides1975}.

Among them, the MTM is completely integrable by the inverse scattering transform~\cite{KuznetsovMikhailov1977,KaupNewell1977}, and in nonlinear optics it appears as a particular case of the coupled-mode system that describes gap solitons in fiber Bragg gratings~\cite{AcevesWabnitz1989,deSterkeSipe1994}. Its spectral properties and orbital stability have been studied with squared eigenfunctions~\cite{KaupLakoba1996}, a block-diagonalization of the coupled-mode equations~\cite{ChugunovaPelinovsky2006}, an additional conserved quantity~\cite{PelinovskyShimabukuro2014}, and the auto-B\"acklund transformation~\cite{ContrerasPelinovskyShimabukuro2016}, whereas non-integrable deformations of coupled-mode systems are known to develop oscillatory instabilities~\cite{BarashenkovPelinovskyZemlyanaya1998,BarashenkovZemlyanaya2000}.

These models are conservative, but they can be extended to include balanced gain and loss while preserving $\mathcal{PT}$ symmetry, that is, invariance under combined parity reflection ($\mathcal{P}$) and time reversal ($\mathcal{T}$). This symmetry was introduced in quantum mechanics, where it allows non-Hermitian Hamiltonians to have purely real spectra~\cite{BenderBoettcher1998}. Over the last two decades, $\mathcal{PT}$-symmetric systems, which can also support solitary waves, have been widely studied in photonics, nonlinear waveguides, and lattice dynamics~\cite{KonotopYangZezyulin2016,ElGanainy2018}.

In a Dirac equation, however, it is not easy to include gain and loss without losing the Lorentz covariance or the stability of the linear vacuum. Diagonal gain-loss terms destabilize the vacuum, and some stable alternatives are not covariant~\cite{AlexeevaBarashenkovSaxena2019}. Alexeeva, Barashenkov, and Saxena~\cite{AlexeevaBarashenkovSaxena2019} avoided both problems by replacing the mass term $\psi$ with the chiral term $(I_2-\Gamma\gamma^5)\psi$, which is Lorentz covariant and had already been used in $\mathcal{PT}$-symmetric Dirac models~\cite{BenderJonesRivers2005,CuevasMaraver2016}. Here $\psi=(u,v)^T$ is a two-component spinor, $\gamma^0,\gamma^1$ are the $(1+1)$-dimensional Dirac matrices, $\gamma^5=\gamma^0\gamma^1$, and $\Gamma\in(-1,1)$ measures the gain-loss strength, with spatial parity reversing the sign of $\Gamma$. With this term the linear dispersion relation is real for $|\Gamma|<1$, with an open spectral gap $(-\Omega,\Omega)$ of half-width $\Omega=\sqrt{1-\Gamma^2}$.

The cubic $\mathcal{PT}$-symmetric Thirring model is gauge equivalent to the integrable conservative MTM~\cite{AlexeevaBarashenkovSaxena2019}. When the nonlinearity exponent $\kappa$ differs from the cubic value $\kappa=1$, however, integrability is lost, and both the conservation laws and the stability of the solitons change~\cite{CooperKhareMihailaSaxena2010,BerkolaikoComechSukhtayev2015}. In the conservative vector--vector limit ($\Gamma=0$), a recent lattice study~\cite{JacobsKhareCooper2026} mapped the linearized spectrum of the generalized massive Thirring model at positive and negative frequencies. For $\kappa>2$ it confirmed a real instability above the threshold given by the slope of the charge. At negative frequencies it found another real instability, where the energy is negative, and complex quartets on both sides of the integrable case. For the scalar interaction, the stability of solitary waves has been studied in Refs.~\cite{ShaoEtAl2014,BerkolaikoComech2012,ComechGuanGustafson2014,BoussaidComech2016,ComechPhanStefanov2017,BoussaidComech2019}.

A companion paper~\cite{CarrenoNavas2026} treats the generalized $\mathcal{PT}$-symmetric Gross--Neveu equation with scalar--scalar power nonlinearity $|\bar\psi\psi|^\kappa\psi$. In that model the energy and a $\mathcal{PT}$-modified momentum are conserved with gain and loss, whereas the charge is not, and gain and loss together with higher powers $\kappa>2$ shrink the stability domain of the solitons. That paper proposed the generalized $\mathcal{PT}$-symmetric Thirring model, with its vector current--current interaction, as one of the next cases to study.

Unlike in scalar equations of nonlinear Schr\"odinger (NLS) type, the quadratic part of the energy of Dirac equations is already indefinite and unbounded from below. The standard energy--charge arguments of Grillakis, Shatah, and Strauss~\cite{GrillakisShatahStrauss1987} therefore do not apply directly, and stability has to be studied through the spectrum of the linearized operator~\cite{KapitulaPromislow2013}. Moreover, nonrelativistic models such as the NLS equation have only one stability condition at the zero eigenvalue of this operator, the classical Vakhitov--Kolokolov (VK) condition~\cite{GrillakisShatahStrauss1987,KapitulaPromislow2013,VakhitovKolokolov1973}, which comes from the $U(1)$ phase invariance. In one spatial dimension the symmetries generate a four-dimensional generalized kernel at $\lambda=0$ in both cases. However, Galilean boosts impose no further condition, whereas in relativistic models the Lorentz boosts give a second one~\cite{BerkolaikoComechSukhtayev2015,BoussaidComech2019}.

Here we study an extended $\mathcal{PT}$-symmetric massive Thirring model in $1+1$ dimensions with arbitrary nonlinearity exponent $\kappa>0$ and chiral gain-loss strength $\Gamma\in(-1,1)$, which parity symmetry allows us to restrict to $0\le\Gamma<1$. The model preserves $U(1)$ gauge invariance, $\mathcal{PT}$ covariance, and Lorentz covariance for all parameters. The vector current--current coupling conserves a weighted $U(1)$ charge for every $\kappa>0$. The canonical energy and momentum are not conserved when $\Gamma\neq 0$, and modified laws that replace them are known only for $\kappa=1$~\cite{AlexeevaBarashenkovSaxena2019}. Although the model is in general neither integrable nor Hermitian, its stationary equations can be integrated by quadratures, and they give exponentially localized solitons in closed form at every frequency of the spectral gap $|\omega|<\Omega$.

For nonzero gain and loss ($\Gamma\neq 0$), the linearized operator is not self-adjoint, because the two spinor components have different weights. For this reason, the adjoint kernel could not be found in closed form in $\mathcal{PT}$-symmetric Dirac systems with scalar interaction~\cite{CarrenoNavas2026}. For our model we find it explicitly by means of a weighted intertwining identity, inspired by the metric-operator formulation of pseudo-Hermiticity~\cite{Mostafazadeh2002}. Projecting the four-dimensional generalized kernel onto this adjoint kernel gives a generalized VK criterion with two conditions, a charge condition on the slope of the soliton charge and a boost condition that comes from Lorentz covariance. At $\Gamma=0$, the boost condition reduces to the vanishing of the soliton energy, as is known for conservative nonlinear Dirac models~\cite{BerkolaikoComechSukhtayev2015,BoussaidComech2019}. The charge threshold exists only for $\kappa>2$, at positive frequency, whereas the boost threshold exists for every $\kappa\neq 1$, at negative frequency, in agreement with the numerical results at selected exponents for $\Gamma=0$ in Ref.~\cite{BerkolaikoComechSukhtayev2015}. Because both thresholds are proportional to $\sqrt{1-\Gamma^2}$, gain and loss neither create nor remove them, and the integrable cubic model $\kappa=1$ is the only one without thresholds. A Lyapunov--Schmidt reduction then gives the leading-order eigenvalue splitting at either threshold in terms of two real bifurcation coefficients.

The signs of these coefficients and the rest of the spectrum have to be determined numerically. We calculate the coefficients with spectral collocation and the spectrum with a two-stage method, which uses an absorbing layer in the first stage and the Evans function in the second. Both coefficients are positive at every sampled point of the parameter space, so a real unstable eigenvalue appears beyond each generalized VK threshold. Inside the window delimited by these thresholds, which we call generalized-VK-stable, we find no nonzero real eigenvalues at any sampled point. The instabilities there are oscillatory and come from eigenvalue quartets, which for every sampled $\kappa\neq 1$ form a main band of unstable frequencies in the lower part of the window and, at some exponents, weaker secondary bands near $\omega=0$.

Our main physical result is that gain and loss act on this oscillatory instability in opposite ways for $\kappa<1$ and for $\kappa>1$. For every exponent $\kappa<1$ studied, the main band remains open, and its largest growth rate relative to the gap increases with $\Gamma$. For $\kappa>1$ the growth rate decreases instead, and for $\kappa>\kappa_*\approx 1.115$ the main band closes at a threshold $\Gamma_{\mathrm{stab}}(\kappa)$. For exponents up to $\kappa\approx 2$, we find no other quartets in the window above this threshold. For larger exponents, a weaker secondary band near $\omega=0$ can remain after the main band has closed, and above $\kappa\approx 2.3$ it persists up to the largest $\Gamma$ studied. Gain and loss can therefore stabilize solitons that are unstable without them, whereas in the $\mathcal{PT}$-symmetric Gross--Neveu model they reduce the stability domain~\cite{CarrenoNavas2026}.

The paper is organized as follows. Section~\ref{sec:model} presents the model, its symmetries, and its conservation and balance laws, and Section~\ref{sec:solitons} constructs the stationary solitons. Section~\ref{sec:linearization} derives the linearized problem and determines the adjoint kernel. Section~\ref{sec:vk} uses it to obtain the generalized VK criterion, classify its thresholds, and derive the splitting laws of the eigenvalues. Section~\ref{sec:numerics} determines numerically the signs of the bifurcation coefficients and the stability diagrams, and Section~\ref{sec:conclusions} gives the conclusions. The longer proofs are in Appendices~\ref{app:conservation}--\ref{app:ls}.

%%--------------------------------------------------------------------
\section{Model, Symmetries, and Conservation Laws}
\label{sec:model}
%%--------------------------------------------------------------------

This section presents the model in covariant form and in components, describes its symmetries, and determines which conservation laws still hold when gain and loss are present and the nonlinearity is not cubic. For a nonlinearity exponent $\kappa>0$ and a gain-loss parameter $\Gamma\in(-1,1)$, the extended $\mathcal{PT}$-symmetric massive Thirring model is defined in covariant form by
\begin{equation}
  i\gamma^\mu\partial_\mu\psi+(I_2-\Gamma\gamma^5)\psi
  +\frac{1}{2}S[\psi]^{\frac{\kappa-1}{2}}J_\mu[\psi]\gamma^\mu\psi=0,
  \label{eq:model-covariant}
\end{equation}
where we work in $1+1$ spacetime dimensions with coordinates $(x^0,x^1)=(t,x)$ and Minkowski metric $\eta^{\mu\nu}=\mathrm{diag}(1,-1)$, fixing the real chiral representation for the Dirac matrices:
\begin{equation}
  \gamma^0=\begin{pmatrix}0&1\\1&0\end{pmatrix},
  \qquad
  \gamma^1=\begin{pmatrix}0&1\\-1&0\end{pmatrix},
  \qquad
  \gamma^5=\gamma^0\gamma^1=\begin{pmatrix}-1&0\\0&1\end{pmatrix},
  \label{eq:gamma-matrices}
\end{equation}
which satisfy the Clifford and chiral relations
\begin{equation}
  \{\gamma^\mu,\gamma^\nu\}=2\eta^{\mu\nu}I_2,
  \qquad
  \{\gamma^5,\gamma^\mu\}=0,
  \qquad
  (\gamma^5)^2=I_2.
  \label{eq:clifford}
\end{equation}
For a two-component Dirac spinor $\psi=(u,v)^T$ with Dirac adjoint $\bar\psi=\psi^\dagger\gamma^0=(v^*,u^*)$, the standard Dirac current and the scalar invariant entering Eq.~\eqref{eq:model-covariant} are defined by $J^\mu[\psi]=\bar\psi\gamma^\mu\psi$ and $S[\psi]=\frac{1}{4}J_\mu[\psi]J^\mu[\psi]$, respectively. In the chiral basis~\eqref{eq:gamma-matrices}, they read
\begin{equation}
  J^0[\psi]=|u|^2+|v|^2,
  \qquad
  J^1[\psi]=|v|^2-|u|^2,
  \qquad
  S[\psi]=|u|^2|v|^2.
  \label{eq:J-S-components}
\end{equation}

At $\kappa=1$, Eq.~\eqref{eq:model-covariant} reduces to the cubic $\mathcal{PT}$-symmetric Thirring model of Ref.~\cite{AlexeevaBarashenkovSaxena2019}, whereas at $\Gamma=0$ it reduces to the conservative generalized massive Thirring model~\cite{CooperKhareMihailaSaxena2010,JacobsKhareCooper2026,BerkolaikoComechSukhtayev2015}. From Eq.~\eqref{eq:model-covariant}, writing $J_\mu[\psi]\gamma^\mu=J^0[\psi]\gamma^0-J^1[\psi]\gamma^1$ and using Eqs.~\eqref{eq:gamma-matrices} and~\eqref{eq:J-S-components}, the second and first rows show that the spinor components satisfy the coupled partial differential system
\begin{align}
  i(u_t-u_x)+(1-\Gamma)v+u|u|^{\kappa-1}|v|^{\kappa+1}&=0,
  \label{eq:eom-u}\\
  i(v_t+v_x)+(1+\Gamma)u+v|u|^{\kappa+1}|v|^{\kappa-1}&=0.
  \label{eq:eom-v}
\end{align}
The off-diagonal mass coefficients $1\mp\Gamma$ are positive because $|\Gamma|<1$. At $|\Gamma|=1$ one of them vanishes and the linear spectral gap closes (see Remark~\ref{rem:linear-dispersion} below).

\subsection{Symmetries and linear dispersion relation}
\label{subsec:symmetries}

Both the construction of the solitons and the study of their stability rely on the symmetries of Eq.~\eqref{eq:model-covariant}.

\begin{proposition}
\label{prop:symmetries}
For every $\Gamma\in(-1,1)$ and $\kappa>0$, the extended Thirring system~\eqref{eq:model-covariant} has the following symmetries:
\begin{enumerate}
  \item[(i)] \emph{Gauge and translation invariance:} Eq.~\eqref{eq:model-covariant} is invariant under global $U(1)$ phase rotations $\psi\mapsto e^{i\vartheta}\psi$ ($\vartheta\in\mathbb{R}$) and spacetime translations $(t,x)\mapsto(t+t_0,x+x_0)$.
  \item[(ii)] \emph{$\mathcal{PT}$ covariance:} Define the parity operator $\mathcal{P}$ and the time-reversal operator $\mathcal{T}$, acting on spinor fields in the chiral basis~\eqref{eq:gamma-matrices}, by
  \begin{equation}
    (\mathcal{P}\psi)(t,x):=\gamma^0\psi(t,-x),
    \qquad
    (\mathcal{T}\psi)(t,x):=\gamma^0\psi^*(-t,x),
    \label{eq:P-T-def}
  \end{equation}
  whose composition is the antilinear involution
  \begin{equation}
    (\mathcal{PT}\psi)(t,x)=\psi^*(-t,-x).
    \label{eq:PT-action}
  \end{equation}
  The operators $\mathcal{P}$ and $\mathcal{T}$ individually map solutions of Eq.~\eqref{eq:model-covariant} with parameter $\Gamma$ onto solutions with parameter $-\Gamma$, whereas if $\psi$ solves Eq.~\eqref{eq:model-covariant}, then so does $\mathcal{PT}\psi$.
  \item[(iii)] \emph{Lorentz covariance:} For any rapidity $\chi\in\mathbb{R}$, define the Lorentz boost matrix and its spinor representation by
  \begin{equation}
    \Lambda(\chi)=\begin{pmatrix}\cosh\chi&\sinh\chi\\\sinh\chi&\cosh\chi\end{pmatrix},
    \qquad
    S_{\mathrm{L}}(\chi)=e^{-\frac{\chi}{2}\gamma^5}=\mathrm{diag}(e^{\chi/2},e^{-\chi/2}),
    \label{eq:lorentz-def}
  \end{equation}
  and the boost operator $\mathcal{R}_\chi$ acting on spinor fields by
  \begin{equation}
    (\mathcal{R}_\chi\psi)(t,x):=S_{\mathrm{L}}(\chi)\,\psi(\tilde{t},\tilde{x}),
    \label{eq:lorentz-action}
  \end{equation}
  where $(\tilde{t},\tilde{x})^T=\Lambda(\chi)(t,x)^T$. If $\psi$ solves Eq.~\eqref{eq:model-covariant}, then so does $\mathcal{R}_\chi\psi$. In particular, boosting a stationary solution produces a traveling wave moving with velocity $-\tanh\chi$.
\end{enumerate}
\end{proposition}

The proof of this proposition can be found in Appendix~\ref{app:conservation}.

Since $\mathcal{P}$ maps solutions with gain-loss parameter $\Gamma$ onto solutions with $-\Gamma$ (Proposition~\ref{prop:symmetries}(ii)), we assume without loss of generality that $\Gamma\in[0,1)$ in the remainder of the paper. Before studying the conservation laws and the solitons, we check that the vacuum spectrum is real and has an open gap, in which localized states can exist.

\begin{remark}[Linear dispersion and spectral gap]
\label{rem:linear-dispersion}
To determine the linear spectrum of the Dirac vacuum, we linearize Eq.~\eqref{eq:model-covariant} about $\psi=0$ and substitute plane waves $\psi(t,x)=\psi_0 e^{i(kx-\omega_{\mathrm{lin}}t)}$. This leads to the algebraic system $(\omega_{\mathrm{lin}}\gamma^0-k\gamma^1+I_2-\Gamma\gamma^5)\psi_0=0$, whose determinant condition gives the dispersion relation
\[
  \omega_{\mathrm{lin}}^2(k)=k^2+1-\Gamma^2,
  \qquad
  \forall k\in\mathbb{R}.
\]
This dispersion relation coincides with that of the generalized $\mathcal{PT}$-symmetric Gross--Neveu model~\cite{CarrenoNavas2026}, because both models share the same linear part and differ only in the nonlinear term. In general, $\mathcal{PT}$ symmetry only forces the vacuum spectrum to be symmetric with respect to the real axis, so that nonreal frequencies could appear in complex-conjugate pairs. Here, however, for every $-1<\Gamma<1$ the linear Dirac vacuum has a purely real spectrum separated by the open spectral gap $\bigl(-\sqrt{1-\Gamma^2},\sqrt{1-\Gamma^2}\bigr)$, which is widest, $(-1,1)$, at $\Gamma=0$ and shrinks symmetrically as $|\Gamma|$ grows, closing as $|\Gamma|\to 1$. Throughout the paper we denote its half-width by
\begin{equation}
  \Omega:=\sqrt{1-\Gamma^2}\in(0,1].
  \label{eq:Omega-def}
\end{equation}
\end{remark}

\subsection{Charge conservation and energy--momentum balance laws}
\label{subsec:conservation}

We now determine which conservation laws of the integrable cubic MTM still hold for $\Gamma\neq 0$ and $\kappa\neq 1$.

\begin{proposition}[Modified $U(1)$ charge conservation]
\label{prop:charge-conservation}
For any smooth solution $\psi=(u,v)^T$ of Eq.~\eqref{eq:model-covariant} with $\Gamma\in[0,1)$ and $\kappa>0$, the ordinary Dirac current $J^\mu[\psi]=\bar\psi\gamma^\mu\psi$, with components $J^0[\psi]=|u|^2+|v|^2$ and $J^1[\psi]=|v|^2-|u|^2$, is not conserved when $\Gamma\neq 0$, whereas the chirally weighted current
\begin{equation}
  j^\mu[\psi]:=\bar\psi\gamma^\mu(I_2-\Gamma\gamma^5)\psi
  \label{eq:jmu-def}
\end{equation}
satisfies the continuity equation
\begin{equation}
  \partial_\mu j^\mu[\psi]=0.
  \label{eq:charge-continuity}
\end{equation}
Consequently, for localized solutions with vanishing boundary fluxes, the total $U(1)$ charge
\begin{equation}
  Q[\psi]=\int_{\mathbb{R}} j^0[\psi](t,x)\,dx=\int_{\mathbb{R}}\bigl((1+\Gamma)|u|^2+(1-\Gamma)|v|^2\bigr)\,dx
  \label{eq:total-charge-def}
\end{equation}
is conserved in time (cf.\ Ref.~\cite{AlexeevaBarashenkovSaxena2019} for $\kappa=1$).
\end{proposition}

Evaluated on the stationary solitons of Section~\ref{sec:solitons}, the charge~\eqref{eq:total-charge-def} defines the function $\mathcal{Q}(\omega)$ that enters the generalized Vakhitov--Kolokolov criterion of Section~\ref{sec:vk}. The continuity equation of Proposition~\ref{prop:charge-conservation} holds for every $\Gamma$ and $\kappa$, whereas source terms appear in the balance laws of the canonical energy and momentum when $\Gamma\neq 0$.

\begin{proposition}[Energy--momentum balance laws]
\label{prop:energy-momentum-balance}
Smooth solutions of Eqs.~\eqref{eq:eom-u}--\eqref{eq:eom-v} satisfy the local energy and momentum balance laws
\begin{align}
  \partial_t\mathcal{H}_\kappa+\partial_x\mathcal{J}_\kappa
  &=-i\Gamma(uv^*-u^*v)\,S[\psi]^{\frac{\kappa-1}{2}}J^0[\psi],
  \label{eq:energy-balance-kappa}\\
  \partial_t\mathcal{P}_\kappa+\partial_x\Theta_\kappa
  &=i\Gamma(uv^*-u^*v)\,S[\psi]^{\frac{\kappa-1}{2}}J^1[\psi],
  \label{eq:momentum-balance-kappa}
\end{align}
where the energy density $\mathcal{H}_\kappa$, energy flux $\mathcal{J}_\kappa$, momentum density $\mathcal{P}_\kappa$, and momentum flux $\Theta_\kappa$ are defined by
\begin{equation}
\begin{aligned}
  \mathcal{H}_\kappa&=\frac{i}{2}(u_xu^*-u_x^*u-v_xv^*+v_x^*v)-(uv^*+u^*v)-\frac{2}{\kappa+1}|u|^{\kappa+1}|v|^{\kappa+1},\\
  \mathcal{J}_\kappa&=\frac{i}{2}(u_t^*u-u_tu^*+v_tv^*-v_t^*v)+\Gamma(uv^*+u^*v),\\
  \mathcal{P}_\kappa&=\frac{i}{2}(u_xu^*-u_x^*u+v_xv^*-v_x^*v)+\Gamma(uv^*+u^*v),\\
  \Theta_\kappa&=\frac{i}{2}(u_t^*u-u_tu^*+v_t^*v-v_tv^*)-(uv^*+u^*v)-\frac{2}{\kappa+1}|u|^{\kappa+1}|v|^{\kappa+1}.
\end{aligned}
\label{eq:raw-HP-densities}
\end{equation}
\end{proposition}

The proofs of Propositions~\ref{prop:charge-conservation} and~\ref{prop:energy-momentum-balance} can be found in Appendix~\ref{app:conservation}.

In the cubic integrable case $\kappa=1$, both right-hand sides of Eqs.~\eqref{eq:energy-balance-kappa}--\eqref{eq:momentum-balance-kappa} are exact spacetime divergences. Moving them to the left-hand sides gives modified energy and momentum densities that are exactly conserved, as shown in Ref.~\cite{AlexeevaBarashenkovSaxena2019}.

Translation invariance does not guarantee the conservation of energy and momentum in this model. To see why, we consider the Lagrangian density
\[
  \mathcal{L}_\kappa=\frac{i}{2}\bigl(\bar\psi\gamma^\mu\partial_\mu\psi-\partial_\mu\bar\psi\,\gamma^\mu\psi\bigr)
  +\bar\psi(I_2-\Gamma\gamma^5)\psi+\frac{2}{\kappa+1}S[\psi]^{\frac{\kappa+1}{2}},
\]
whose variation with respect to $\bar\psi$ gives Eq.~\eqref{eq:model-covariant}. This density is real for $\Gamma=0$, but it is complex for $\Gamma\neq 0$, because $\bar\psi\gamma^5\psi=u^*v-uv^*$ is purely imaginary. Noether's theorem therefore does not apply, and the charge law of Proposition~\ref{prop:charge-conservation} follows directly from the field equations instead.

In the generalized $\mathcal{PT}$-symmetric Gross--Neveu model~\cite{CarrenoNavas2026}, by contrast, the energy and a modified momentum are conserved for all $\kappa>0$ but the charge is not. In our model, the charge law of Proposition~\ref{prop:charge-conservation} is enough to reduce the stationary equations to a system that we solve explicitly in Section~\ref{sec:solitons}.
%%--------------------------------------------------------------------
\section{Stationary Solitons}
\label{sec:solitons}
%%--------------------------------------------------------------------

We now look for nontrivial localized stationary solutions of Eqs.~\eqref{eq:eom-u}--\eqref{eq:eom-v}. Their frequencies will turn out to lie in the spectral gap $(-\Omega,\Omega)$ of Remark~\ref{rem:linear-dispersion}. Following classical constructions for $(1+1)$-dimensional massive fermion models~\cite{LeeKuoGavrielides1975,AlexeevaBarashenkovSaxena2019}, we write these solutions in the polar form
\begin{equation}
  u_s(t,x)=a(x)e^{i\theta(x)}e^{-i\omega t},
  \qquad
  v_s(t,x)=b(x)e^{i\varphi(x)}e^{-i\omega t},
  \qquad
  a(x),b(x)\ge 0,
  \label{eq:soliton-ansatz}
\end{equation}
with smooth real amplitude functions $a,b$, real phases $\theta,\varphi$, and frequency $\omega\in\mathbb{R}$, satisfying $(a,b)\not\equiv(0,0)$ and $a(x),b(x)\to 0$ as $|x|\to\infty$, and we write $\psi_s:=(u_s,v_s)^T$. Introducing the relative phase and phase sum
\begin{equation}
  \eta(x):=\varphi(x)-\theta(x),
  \qquad
  \beta(x):=\theta(x)+\varphi(x),
  \label{eq:eta-beta-def}
\end{equation}
and substituting Eq.~\eqref{eq:soliton-ansatz} into Eqs.~\eqref{eq:eom-u}--\eqref{eq:eom-v} gives the four-dimensional stationary system
\begin{align}
  a_x&=(1-\Gamma) b\sin\eta,
  \label{eq:ax-stat}\\
  b_x&=(1+\Gamma) a\sin\eta,
  \label{eq:bx-stat}\\
  \theta_x&=-\omega-(1-\Gamma)\frac{b}{a}\cos\eta-a^{\kappa-1}b^{\kappa+1},
  \label{eq:thetax-stat}\\
  \varphi_x&=\omega+(1+\Gamma)\frac{a}{b}\cos\eta+a^{\kappa+1}b^{\kappa-1},
  \label{eq:phix-stat}
\end{align}
where Eqs.~\eqref{eq:ax-stat}--\eqref{eq:bx-stat} hold on $\mathbb{R}$ and Eqs.~\eqref{eq:thetax-stat}--\eqref{eq:phix-stat} hold wherever $a,b>0$.

For a localized stationary solution, the charge flux $j^1[\psi_s]=(1-\Gamma)b^2-(1+\Gamma)a^2$ of Proposition~\ref{prop:charge-conservation} vanishes. Together with Eq.~\eqref{eq:bx-stat}, this implies that every nontrivial solution has $a,b>0$ on $\mathbb{R}$, and Eqs.~\eqref{eq:ax-stat}--\eqref{eq:phix-stat} then reduce to a smaller system, which gives all the exponentially localized solitons in closed form.

\begin{theorem}[Existence and closed-form soliton family]
\label{thm:soliton}
For $\Gamma\in[0,1)$ and $\kappa>0$, nontrivial exponentially localized stationary solitons~\eqref{eq:soliton-ansatz} of Eqs.~\eqref{eq:eom-u}--\eqref{eq:eom-v} exist if and only if
\begin{equation}
  |\omega|<\Omega=\sqrt{1-\Gamma^2}.
  \label{eq:existence-conditions}
\end{equation}
Whenever Eq.~\eqref{eq:existence-conditions} holds, the amplitudes satisfy $a(x),b(x)>0$ on $\mathbb{R}$ and obey the pointwise balance
\begin{equation}
  a(x)=\alpha b(x),
  \qquad
  \alpha:=\sqrt{\frac{1-\Gamma}{1+\Gamma}}\in(0,1].
  \label{eq:alpha-constraint}
\end{equation}
We define the decay rate and the phase scale
\[
  \varepsilon:=\sqrt{\Omega^2-\omega^2}>0,
  \qquad
  s_*:=\sqrt{\frac{\Omega+\omega}{\Omega-\omega}}>0.
\]
Up to spatial translations $x_0\in\mathbb{R}$ and global phase shifts $\beta_0\in\mathbb{R}$, every nontrivial exponentially localized soliton is then given by
\begin{align}
  b(x)&=\left[\frac{(\kappa+1)(1+\Gamma)\alpha^{1-\kappa}\varepsilon^2}
    {\omega+\Omega\cosh\bigl(2\kappa\varepsilon(x-x_0)\bigr)}\right]^{\frac{1}{2\kappa}},
  \qquad
  a(x)=\alpha b(x),
  \label{eq:b-explicit}\\
  \eta(x)&=\pi+2\arctan\!\left(\frac{\tanh\bigl(\kappa\varepsilon(x-x_0)\bigr)}{s_*}\right),
  \qquad
  \beta(x)=\beta_0-\frac{\kappa+1}{\kappa}\Gamma\bigl(\eta(x)-\pi\bigr),
  \label{eq:eta-beta-explicit}
\end{align}
with individual phases
\begin{align}
  \theta(x)&=\frac{\beta_0-\pi}{2}-\frac{\kappa+(\kappa+1)\Gamma}{\kappa}
    \arctan\!\left(\frac{\tanh\bigl(\kappa\varepsilon(x-x_0)\bigr)}{s_*}\right),
  \label{eq:theta-explicit}\\
  \varphi(x)&=\frac{\beta_0+\pi}{2}+\frac{\kappa-(\kappa+1)\Gamma}{\kappa}
    \arctan\!\left(\frac{\tanh\bigl(\kappa\varepsilon(x-x_0)\bigr)}{s_*}\right).
  \label{eq:phi-explicit}
\end{align}
Moreover, $a,b,\theta,\varphi\in C^\infty(\mathbb{R})$ and $b(x)$ decays as $O(e^{-\varepsilon|x-x_0|})$ as $|x|\to\infty$, independently of $\kappa$.
\end{theorem}

The proof of this theorem can be found in Appendix~\ref{app:solitons}, which also shows that the formal extension of Eq.~\eqref{eq:model-covariant} to $\kappa\le 0$ admits no localized solitons. The existence threshold $|\omega|<\Omega=\sqrt{1-\Gamma^2}$ does not depend on $\kappa$, as in the scalar--scalar Gross--Neveu model~\cite{CarrenoNavas2026}. In the conservative limit $\Gamma=0$, the family~\eqref{eq:b-explicit}--\eqref{eq:phi-explicit} contains both the positive-frequency solitons of Ref.~\cite{CooperKhareMihailaSaxena2010} and their negative-frequency extension~\cite{BerkolaikoComechSukhtayev2015,JacobsKhareCooper2026}.

The stability conditions of Section~\ref{sec:vk} are expressed through two integrals of the soliton profile. The first is the soliton charge, obtained by evaluating the charge~\eqref{eq:total-charge-def} on $\psi_s$, and the second is an integral of the nonlinear amplitude:
\begin{equation}
  \mathcal{Q}(\omega):=Q[\psi_s]=2(1-\Gamma)\int_{\mathbb{R}}b(x;\omega)^2\,dx,
  \qquad
  B_\kappa(\omega):=\int_{\mathbb{R}}b(x;\omega)^{2\kappa+2}\,dx.
  \label{eq:Q-Bkappa-def}
\end{equation}
These two integrals also determine the total energy and momentum of the soliton, as the next proposition shows.

\begin{proposition}[Stationary energy and momentum]
\label{prop:stationary-observables}
For all $\Gamma\in[0,1)$, $\kappa>0$, and $|\omega|<\Omega$, the total stationary momentum and energy~\eqref{eq:raw-HP-densities} evaluated on the soliton family~\eqref{eq:b-explicit}--\eqref{eq:phi-explicit} satisfy
\begin{equation}
  P_\kappa:=\int_{\mathbb{R}}\mathcal{P}_\kappa\,dx=-\frac{\Gamma\omega}{\Omega^2}\mathcal{Q}(\omega),
  \qquad
  H_\kappa:=\int_{\mathbb{R}}\mathcal{H}_\kappa\,dx=\frac{\omega}{\Omega^2}\mathcal{Q}(\omega)+\frac{2\kappa}{\kappa+1}\alpha^{\kappa+1}B_\kappa(\omega).
  \label{eq:stationary-HP-general}
\end{equation}
\end{proposition}

\begin{proof}
Using the stationary phase equations~\eqref{eq:thetax-stat}--\eqref{eq:phix-stat} together with $a=\alpha b$, we calculate
\[
  -a^2\theta_x-b^2\varphi_x
  =\omega(a^2-b^2)-2\Gamma ab\cos\eta
  =-\frac{2\Gamma\omega}{1+\Gamma}b^2-2\Gamma ab\cos\eta,
\]
\[
  -a^2\theta_x+b^2\varphi_x
  =\omega(a^2+b^2)+2ab\cos\eta+2a^{\kappa+1}b^{\kappa+1}
  =\frac{2\omega}{1+\Gamma}b^2+2ab\cos\eta+2\alpha^{\kappa+1}b^{2\kappa+2}.
\]
On the stationary soliton the densities~\eqref{eq:raw-HP-densities} read
\begin{align*}
  \mathcal{P}_\kappa&=-a^2\theta_x-b^2\varphi_x+2\Gamma ab\cos\eta,\\
  \mathcal{H}_\kappa&=-a^2\theta_x+b^2\varphi_x-2ab\cos\eta-\frac{2}{\kappa+1}a^{\kappa+1}b^{\kappa+1}.
\end{align*}
When we substitute the previous expressions, the terms with $\cos\eta$ cancel in both densities. With $j^0[\psi_s]=2(1-\Gamma)b^2$, we obtain the pointwise relations
\[
  \mathcal{P}_\kappa=-\frac{\Gamma\omega}{\Omega^2}j^0[\psi_s],
  \qquad
  \mathcal{H}_\kappa=\frac{\omega}{\Omega^2}j^0[\psi_s]+\frac{2\kappa}{\kappa+1}\alpha^{\kappa+1}b^{2\kappa+2}.
\]
Integrating over $\mathbb{R}$ and using Eq.~\eqref{eq:Q-Bkappa-def} yields Eq.~\eqref{eq:stationary-HP-general}.
\end{proof}

%%--------------------------------------------------------------------
\section{Linearized Spectral Problem and Adjoint Kernel}
\label{sec:linearization}
%%--------------------------------------------------------------------

This section sets up the linear stability problem. We derive the linearized operator, identify the zero modes generated by the symmetries of Section~\ref{sec:model}, and determine the kernel of its adjoint, which provides the solvability conditions used in Section~\ref{sec:vk}. To examine the linear stability of the stationary soliton~\eqref{eq:soliton-ansatz}, we write small perturbations in the co-moving phase frame as
\begin{equation}
  u=e^{i(\theta-\omega t)}(a+p_1+iq_1),
  \qquad
  v=e^{i(\varphi-\omega t)}(b+p_2+iq_2),
  \label{eq:perturbation-ansatz}
\end{equation}
where $p_1,p_2,q_1,q_2$ are real-valued fields forming $\Psi(t,x):=(p_1,p_2,q_1,q_2)^T\in H^1(\mathbb{R};\mathbb{R}^4)$. Setting $\widetilde{w}:=p_1+iq_1$ and $\widetilde{z}:=p_2+iq_2$ gives the local-frame perturbation $(a+\widetilde{w},b+\widetilde{z})$. Before carrying out this expansion, we note why it is well defined for every $\kappa>0$, including $0<\kappa<1$.

\begin{remark}
\label{rem:regularity-linearized}
For $0<\kappa<1$ the nonlinearity is not differentiable where $u$ or $v$ vanishes. The soliton amplitudes $a,b$ are, however, strictly positive on $\mathbb{R}$, so the pointwise linearization along $\psi_s$ is well defined. Its coefficients involve the nonlinear envelope
\begin{equation}
  \mathcal{N}(x):=a(x)^{\kappa-1}b(x)^{\kappa+1}=\alpha^{\kappa-1}b(x)^{2\kappa},
  \label{eq:N-env-def}
\end{equation}
which, by Eq.~\eqref{eq:b-explicit}, is smooth and decays as $O(e^{-2\kappa\varepsilon|x|})$ for every $\kappa>0$. Since $a/b=\alpha$ is constant, all coefficients of the linearized operator are smooth bounded functions of $\mathcal{N}$, $\cos\eta$, and $\sin\eta$, and the operator maps $H^1(\mathbb{R};\mathbb{R}^4)$ boundedly into $L^2(\mathbb{R};\mathbb{R}^4)$.
\end{remark}

We expand the nonlinearities in Eqs.~\eqref{eq:eom-u}--\eqref{eq:eom-v} to first order in $(\widetilde{w},\widetilde{z})$. Since $a=\alpha b$, the stationary phase equations~\eqref{eq:thetax-stat}--\eqref{eq:phix-stat} give
\[
  \omega+\theta_x+\mathcal{N}=\omega-\varphi_x+\alpha^2\mathcal{N}=-\Omega\cos\eta(x),
\]
and the complex linearized equations are
\begin{align}
  i(\widetilde{w}_t-\widetilde{w}_x)-\Omega\cos\eta\,\widetilde{w}+(1-\Gamma)e^{i\eta}\widetilde{z}
  +\frac{\mathcal{N}}{2}\bigl[(\kappa-1)(\widetilde{w}+\widetilde{w}^*)+(\kappa+1)\alpha(\widetilde{z}+\widetilde{z}^*)\bigr]&=0,
  \label{eq:lin-wtilde}\\[4pt]
  i(\widetilde{z}_t+\widetilde{z}_x)-\Omega\cos\eta\,\widetilde{z}+(1+\Gamma)e^{-i\eta}\widetilde{w}
  +\frac{\alpha\mathcal{N}}{2}\bigl[(\kappa+1)(\widetilde{w}+\widetilde{w}^*)+(\kappa-1)\alpha(\widetilde{z}+\widetilde{z}^*)\bigr]&=0.
  \label{eq:lin-ztilde}
\end{align}
Introducing the canonical $4\times 4$ symplectic matrix
\begin{equation}
  \mathbb{J}:=\begin{pmatrix}0&I_2\\-I_2&0\end{pmatrix}
  \qquad (\mathbb{J}^T=-\mathbb{J},\ \mathbb{J}^2=-I_4),
  \label{eq:J-def}
\end{equation}
and separating real and imaginary parts in Eqs.~\eqref{eq:lin-wtilde}--\eqref{eq:lin-ztilde} puts the linearized evolution into canonical symplectic form:
\begin{equation}
  \mathbb{J}\Psi_t=\mathbb{H}\Psi,
  \qquad
  \mathbb{H}:=\begin{pmatrix}\mathcal{C}(x)&-\gamma^5\partial_x-\mathcal{A}(x)\\\gamma^5\partial_x+\mathcal{A}(x)&\mathcal{B}(x)\end{pmatrix},
  \label{eq:symplectic-evolution}
\end{equation}
with $2\times 2$ matrix blocks
\begin{equation}
\begin{aligned}
  \mathcal{A}(x)&=\sin\eta(x)\begin{pmatrix}0&1-\Gamma\\-(1+\Gamma)&0\end{pmatrix},
  \qquad
  \mathcal{B}(x)=\cos\eta(x)\begin{pmatrix}-\Omega&1-\Gamma\\1+\Gamma&-\Omega\end{pmatrix},\\[4pt]
  \mathcal{C}(x)&=\mathcal{B}(x)+\mathcal{N}(x)\begin{pmatrix}\kappa-1&(\kappa+1)\alpha\\(\kappa+1)\alpha&(\kappa-1)\alpha^2\end{pmatrix}.
\end{aligned}
\label{eq:ABC0-blocks}
\end{equation}
The gain-loss asymmetry enters only through the off-diagonal factors $1\pm\Gamma$ of $\mathcal{A}$ and $\mathcal{B}$, whereas the nonlinear contribution to $\mathcal{C}$ is a symmetric matrix multiplied by the envelope~\eqref{eq:N-env-def}.

Equivalently, $\Psi_t=\mathcal{L}\Psi$ with spectral generator $\mathcal{L}:=-\mathbb{J}\mathbb{H}$. Separating variables via $\Psi(t,x)=e^{\lambda t}\Phi(x)$ produces the first-order symplectic spectral problem~\cite{ChugunovaPelinovsky2006,KapitulaPromislow2013}
\begin{equation}
  \lambda\mathbb{J}\Phi=\mathbb{H}\Phi
  \qquad\Longleftrightarrow\qquad
  \mathcal{L}\Phi=\lambda\Phi.
  \label{eq:spectral-problem}
\end{equation}
The soliton is spectrally stable if no point of the spectrum of $\mathcal{L}$ has $\mathrm{Re}\,\lambda>0$, and unstable otherwise. When $\Gamma\neq 0$, the blocks $\mathcal{B}$ and $\mathcal{C}$ are not symmetric and $\mathcal{A}^T\neq -\mathcal{A}$. Hence $\mathbb{H}$ is \emph{not} self-adjoint in the standard $L^2(\mathbb{R};\mathbb{R}^4)$ inner product $\langle\Phi,\Psi\rangle_{L^2}=\int_{\mathbb{R}}\Phi^T\Psi\,dx$ unless $\Gamma=0$.

\subsection{Symmetry-generated Jordan chain at \texorpdfstring{$\lambda=0$}{lambda=0}}
\label{subsec:jordan-chain}

We obtain a four-dimensional generalized zero eigenspace of $\mathcal{L}$ by differentiating the soliton with respect to its frequency $\omega$ and to the parameters of the symmetries of Proposition~\ref{prop:symmetries}, namely the phase, the position, and the boost.

\begin{proposition}[Symmetry-generated Jordan chain at $\lambda=0$]
\label{prop:jordan-chain}
Center the soliton~\eqref{eq:b-explicit}--\eqref{eq:phi-explicit} at $x_0=0$ with $\beta_0\in\mathbb{R}$ fixed independently of $\omega$, and define the four real vector functions
\begin{equation}
  \Phi_g=\begin{pmatrix}0\\0\\a\\b\end{pmatrix},
  \qquad
  \Phi_x=\begin{pmatrix}a_x\\b_x\\a\theta_x\\b\varphi_x\end{pmatrix},
  \qquad
  \Phi_\omega=-\begin{pmatrix}a_\omega\\b_\omega\\a\theta_\omega\\b\varphi_\omega\end{pmatrix},
  \qquad
  \Phi_{\mathrm{b}}=\begin{pmatrix}\tfrac{1}{2}a\\-\tfrac{1}{2}b\\-\omega xa\\-\omega xb\end{pmatrix}.
  \label{eq:jordan-vectors}
\end{equation}
Then all four vectors~\eqref{eq:jordan-vectors} belong to $H^1(\mathbb{R};\mathbb{R}^4)$, obey the parity relations that $(p_1,p_2)$ is odd and $(q_1,q_2)$ is even for $\Phi_g,\Phi_x$ whereas the reverse parities hold for $\Phi_\omega,\Phi_{\mathrm{b}}$, and satisfy the Jordan chain
\begin{equation}
  \mathbb{H}\Phi_g=0,
  \qquad
  \mathbb{H}\Phi_x=0,
  \qquad
  \mathbb{H}\Phi_\omega=\mathbb{J}\Phi_g,
  \qquad
  \mathbb{H}\Phi_{\mathrm{b}}=\mathbb{J}\Phi_x,
  \label{eq:jordan-H}
\end{equation}
or equivalently
\[
  \mathcal{L}\Phi_g=\mathcal{L}\Phi_x=0,
  \qquad
  \mathcal{L}\Phi_\omega=\Phi_g,
  \qquad
  \mathcal{L}\Phi_{\mathrm{b}}=\Phi_x.
\]
\end{proposition}

\begin{proof}
Because $a,b$ are smooth and decay as $O(e^{-\varepsilon|x|})$, while $\theta_x,\varphi_x$ decay as $O(e^{-2\kappa\varepsilon|x|})$ and $\theta_\omega,\varphi_\omega$ are bounded on $\mathbb{R}$ (with the linear factor $x$ in $\Phi_{\mathrm{b}}$ dominated by $a,b$), all four vectors~\eqref{eq:jordan-vectors} lie in $H^1(\mathbb{R};\mathbb{R}^4)$.

Moreover, since $a,b,a_\omega,b_\omega,\theta_x,\varphi_x$ are even in $x$ and $a_x,b_x,\theta_\omega,\varphi_\omega$ are odd, $\Phi_g,\Phi_x$ have odd upper and even lower components, while $\Phi_\omega,\Phi_{\mathrm{b}}$ have even upper and odd lower components.

Differentiating the continuous families of solutions generated by Proposition~\ref{prop:symmetries} evaluated on $(u_s,v_s)$ produces exact solutions of $\mathbb{J}\Psi_t=\mathbb{H}\Psi$:
\begin{enumerate}
  \item[(i)] \emph{Gauge rotation.} The derivative
  \[
    \partial_\vartheta\bigl(e^{i\vartheta}u_s,e^{i\vartheta}v_s\bigr)\big|_{\vartheta=0}=i(u_s,v_s)
  \]
  gives $(\widetilde{w},\widetilde{z})=(ia,ib)$, that is, $\Psi(t,x)=\Phi_g$. Hence $\mathbb{H}\Phi_g=\mathbb{J}\partial_t\Phi_g=0$.
  \item[(ii)] \emph{Spatial translation.} The derivative $-\partial_{x_0}(u_s,v_s)=\partial_x(u_s,v_s)$ gives
  \[
    (\widetilde{w},\widetilde{z})=(a_x+ia\theta_x,\,b_x+ib\varphi_x),
  \]
  that is, $\Psi(t,x)=\Phi_x$. Hence $\mathbb{H}\Phi_x=\mathbb{J}\partial_t\Phi_x=0$.
  \item[(iii)] \emph{Frequency variation.} Differentiating $(u_s,v_s)$ with respect to $\omega$ yields
  \[
    (\widetilde{w},\widetilde{z})=(a_\omega+ia\theta_\omega,\,b_\omega+ib\varphi_\omega)-it(a,b),
  \]
  that is, $\Psi(t,x)=-\Phi_\omega-t\Phi_g$. Since $\mathbb{J}\partial_t\Psi=-\mathbb{J}\Phi_g$ and $\mathbb{H}\Phi_g=0$, we obtain $\mathbb{H}\Phi_\omega=\mathbb{J}\Phi_g$.
  \item[(iv)] \emph{Lorentz boost.} By Lorentz covariance (Proposition~\ref{prop:symmetries}(iii)), the boosted solitary wave $\mathcal{R}_\chi\psi_s$ at rapidity $\chi$ has components
  \[
    (\mathcal{R}_\chi\psi_s)_1(t,x)=e^{\chi/2}u_s(t\cosh\chi+x\sinh\chi,\,x\cosh\chi+t\sinh\chi),
  \]
  \[
    (\mathcal{R}_\chi\psi_s)_2(t,x)=e^{-\chi/2}v_s(t\cosh\chi+x\sinh\chi,\,x\cosh\chi+t\sinh\chi).
  \]
  Differentiating at $\chi=0$ and using $\partial_tu_s=-i\omega u_s$, $\partial_tv_s=-i\omega v_s$ yields
  \[
    \partial_\chi(\mathcal{R}_\chi\psi_s)_1|_{\chi=0}=\bigl(\tfrac{1}{2}-i\omega x\bigr)u_s+t\partial_xu_s,
    \qquad
    \partial_\chi(\mathcal{R}_\chi\psi_s)_2|_{\chi=0}=\bigl(-\tfrac{1}{2}-i\omega x\bigr)v_s+t\partial_xv_s.
  \]
  In the co-moving variables~\eqref{eq:perturbation-ansatz}, this perturbation reads $\Psi_{\mathrm{L}}(t,x)=\Phi_{\mathrm{b}}+t\Phi_x$. Substituting into $\mathbb{J}\partial_t\Psi_{\mathrm{L}}=\mathbb{H}\Psi_{\mathrm{L}}$ and using $\mathbb{H}\Phi_x=0$ gives $\mathbb{H}\Phi_{\mathrm{b}}=\mathbb{J}\Phi_x$.
\end{enumerate}
Collecting these four identities establishes Eq.~\eqref{eq:jordan-H}, and multiplying on the left by $-\mathbb{J}$ with $\mathbb{J}^2=-I_4$ yields the equivalent $\mathcal{L}$-chain.
\end{proof}

Eigenvalues can bifurcate through $\lambda=0$ when this Jordan chain becomes longer. To find when this happens, we use the Fredholm alternative, which requires an explicit basis of the adjoint kernel $\ker\mathbb{H}^\dagger$.

\subsection{Weighted intertwining and explicit adjoint kernel}
\label{subsec:adjoint}

Although $\mathbb{H}$ is not self-adjoint for $\Gamma\neq 0$, its structure allows us to determine $\ker\mathbb{H}^\dagger$ explicitly. We first construct two linearly independent elements of this kernel with a weighted symmetrization of $\mathbb{H}$. Then we show that there are no others, because the Fredholm index of $\mathbb{H}$ is zero.

Since $(\gamma^5)^T=\gamma^5$ and $(\gamma^5\partial_x)^\dagger=-\gamma^5\partial_x$ in $L^2(\mathbb{R};\mathbb{R}^4)$, the formal $L^2$-adjoint of $\mathbb{H}$ in Eq.~\eqref{eq:symplectic-evolution} is
\begin{equation}
  \mathbb{H}^\dagger=\begin{pmatrix}\mathcal{C}(x)^T&-\gamma^5\partial_x+\mathcal{A}(x)^T\\\gamma^5\partial_x-\mathcal{A}(x)^T&\mathcal{B}(x)^T\end{pmatrix},
  \label{eq:H-adjoint}
\end{equation}
and the adjoint of $\mathcal{L}=-\mathbb{J}\mathbb{H}$ satisfies
\[
  \mathcal{L}^\dagger=\mathbb{H}^\dagger\mathbb{J},
  \qquad
  \ker\mathcal{L}^\dagger=-\mathbb{J}\ker\mathbb{H}^\dagger.
\]

To compensate for the asymmetry between $1+\Gamma$ and $1-\Gamma$ in $\mathcal{A}$, $\mathcal{B}$, and $\mathcal{C}$, motivated by the metric-operator formulation of pseudo-Hermiticity~\cite{Mostafazadeh2002} (where a non-Hermitian operator satisfies $H^\dagger\eta=\eta H$ for a Hermitian metric $\eta$), we introduce the positive-definite diagonal weight matrices and $2\times 2$ antisymmetric unit matrix
\begin{equation}
  G:=\begin{pmatrix}1+\Gamma&0\\0&1-\Gamma\end{pmatrix}=I_2-\Gamma\gamma^5,
  \qquad
  \mathbb{G}:=\begin{pmatrix}G&0\\0&G\end{pmatrix},
  \qquad
  J_0:=\begin{pmatrix}0&-1\\1&0\end{pmatrix}.
  \label{eq:G-matrix-def}
\end{equation}
The next lemma shows that left multiplication by $\mathbb{G}$ symmetrizes the differential part and the linear mass blocks of $\mathbb{H}$. What remains is a single localized term, which comes from the nonlinearity.

\begin{lemma}[Weighted intertwining identity]
\label{lem:weighted-identity}
With $G$, $\mathbb{G}$, and $J_0$ given by Eq.~\eqref{eq:G-matrix-def}, the $2\times 2$ blocks~\eqref{eq:ABC0-blocks} satisfy the intertwining relations
\begin{equation}
  \mathcal{A}^T G=-G\mathcal{A},
  \qquad
  \mathcal{B}^T G=G\mathcal{B},
  \qquad
  \mathcal{C}^T G=G\mathcal{C}+2(\kappa+1)\alpha\Gamma\mathcal{N}(x)J_0.
  \label{eq:block-intertwining}
\end{equation}
Consequently, on $H^1(\mathbb{R};\mathbb{R}^4)$, the operators $\mathbb{H}$ and $\mathbb{H}^\dagger$ obey the weighted intertwining identity
\begin{equation}
  \mathbb{H}^\dagger\mathbb{G}=\mathbb{G}\mathbb{H}+\mathbb{V}(x),
  \qquad
  \mathbb{V}(x):=2(\kappa+1)\alpha\Gamma\mathcal{N}(x)\begin{pmatrix}J_0&0\\0&0\end{pmatrix}.
  \label{eq:HdagG-intertwining}
\end{equation}
\end{lemma}

\begin{proof}
Because $G$ and $\gamma^5$ are diagonal, $G\gamma^5=\gamma^5G$. Calculating directly from Eq.~\eqref{eq:ABC0-blocks} shows that $G$ reverses $\mathcal{A}$ and symmetrizes $\mathcal{B}$ identically:
\begin{align*}
  \mathcal{A}^T G&=\begin{pmatrix}0&-(1-\Gamma^2)\sin\eta\\(1-\Gamma^2)\sin\eta&0\end{pmatrix}=-G\mathcal{A},\\
  \mathcal{B}^T G&=\begin{pmatrix}-(1+\Gamma)\Omega\cos\eta&(1-\Gamma^2)\cos\eta\\(1-\Gamma^2)\cos\eta&-(1-\Gamma)\Omega\cos\eta\end{pmatrix}=G\mathcal{B}.
\end{align*}
For $\mathcal{C}$, the part $\mathcal{B}$ is symmetrized as above, so only the nonlinear part of $\mathcal{C}$ contributes to $\mathcal{C}^TG-G\mathcal{C}$:
\[
  \mathcal{C}^TG-G\mathcal{C}
  =(\kappa+1)\alpha\mathcal{N}\begin{pmatrix}0&(1-\Gamma)-(1+\Gamma)\\(1+\Gamma)-(1-\Gamma)&0\end{pmatrix}
  =2(\kappa+1)\alpha\Gamma\mathcal{N}J_0,
\]
which establishes Eq.~\eqref{eq:block-intertwining}. Assembling the $4\times 4$ blocks of Eq.~\eqref{eq:H-adjoint} and using $G\partial_x=\partial_x G$ yields Eq.~\eqref{eq:HdagG-intertwining} on $H^1(\mathbb{R};\mathbb{R}^4)$.
\end{proof}

The remainder $\mathbb{V}(x)$ vanishes in the conservative limit $\Gamma=0$ and decays as $O(e^{-2\kappa\varepsilon|x|})$ when $|x|\to\infty$. It acts only on the upper two components of a four-vector, so it annihilates $\Phi_g=(0,0,a,b)^T$.

At $\Gamma=0$, where $G=I_2$ and $\mathbb{H}$ is self-adjoint, $\mathcal{L}=-\mathbb{J}\mathbb{H}$ has the Hamiltonian form for which Krein-signature arguments and eigenvalue counts are available~\cite{KapitulaKevrekidisSandstede2004,ChugunovaPelinovsky2010}, although for Dirac operators $\mathbb{H}$ is unbounded from below and such counts require care. For $\Gamma\neq 0$ the nonzero remainder $\mathbb{V}(x)$ means that $\mathbb{H}$ is not symmetric even in the weighted inner product defined by $\mathbb{G}$. These tools therefore do not apply directly, which is one reason why the global spectrum away from $\lambda=0$ is determined numerically in Section~\ref{sec:numerics}.

\begin{theorem}[Exact adjoint zero modes]
\label{thm:adjoint-kernel-explicit}
For all $\Gamma\in[0,1)$, $\kappa>0$, and $|\omega|<\Omega$, define the two real vector functions
\begin{equation}
  \Psi_g^\dagger:=\mathbb{G}\Phi_g=\begin{pmatrix}0\\0\\(1+\Gamma)a\\(1-\Gamma)b\end{pmatrix},
  \qquad
  \Psi_x^\dagger:=\mathbb{G}\Phi_x+\frac{\kappa+1}{\kappa}\frac{\Gamma}{1+\Gamma}\mathcal{N}(x)\,\Psi_g^\dagger.
  \label{eq:adjoint-kernel-vectors}
\end{equation}
Then $\Psi_g^\dagger,\Psi_x^\dagger\in H^1(\mathbb{R};\mathbb{R}^4)$ are linearly independent elements of $\ker\mathbb{H}^\dagger$ that inherit the spatial parity of $\Phi_g$ and $\Phi_x$ (odd upper components and even lower components).
\end{theorem}

\begin{proof}
Because the upper two components of $\Phi_g$ are zero, we have $\mathbb{V}(x)\Phi_g=0$. Applying Lemma~\ref{lem:weighted-identity} to $\Phi_g\in\ker\mathbb{H}$ then gives
\[
  \mathbb{H}^\dagger\Psi_g^\dagger=\mathbb{G}\mathbb{H}\Phi_g+\mathbb{V}(x)\Phi_g=0.
\]

Next, applying Eq.~\eqref{eq:HdagG-intertwining} to $\Phi_x\in\ker\mathbb{H}$ leaves the localized remainder
\[
  \mathbb{H}^\dagger(\mathbb{G}\Phi_x)=\mathbb{V}(x)\Phi_x
  =2(\kappa+1)\alpha\Gamma\mathcal{N}(x)\begin{pmatrix}-b_x\\a_x\\0\\0\end{pmatrix}.
\]
Substituting $a_x=(1-\Gamma)b\sin\eta$ and $b_x=(1+\Gamma)a\sin\eta$ from the stationary equations~\eqref{eq:ax-stat}--\eqref{eq:bx-stat} expresses this remainder directly in terms of $(1+\Gamma)a$ and $(1-\Gamma)b$:
\[
  \mathbb{H}^\dagger(\mathbb{G}\Phi_x)
  =-2(\kappa+1)\alpha\Gamma\mathcal{N}(x)\sin\eta\begin{pmatrix}(1+\Gamma)a\\-(1-\Gamma)b\\0\\0\end{pmatrix}.
\]
It remains to apply $\mathbb{H}^\dagger$ to the second term $\mathcal{N}(x)\Psi_g^\dagger$ in the definition~\eqref{eq:adjoint-kernel-vectors} of $\Psi_x^\dagger$. Because $\mathbb{H}^\dagger\Psi_g^\dagger=0$ and $\Psi_g^\dagger$ has only lower components, the factor $\mathcal{N}(x)$ is differentiated only by the term $-\gamma^5\partial_x$ of Eq.~\eqref{eq:H-adjoint}, so
\[
  \mathbb{H}^\dagger\bigl(\mathcal{N}(x)\Psi_g^\dagger\bigr)
  =\mathcal{N}'(x)\begin{pmatrix}(1+\Gamma)a\\-(1-\Gamma)b\\0\\0\end{pmatrix}.
\]
Since $(1+\Gamma)\alpha=\Omega$, Eq.~\eqref{eq:bx-stat} gives $b_x=\Omega\,b\sin\eta$, hence $\mathcal{N}'=2\kappa\Omega\,\mathcal{N}\sin\eta$. Adding the two contributions,
\[
  \mathbb{H}^\dagger\Psi_x^\dagger
  =2(\kappa+1)\Gamma\,\mathcal{N}(x)\sin\eta\left(\frac{\Omega}{1+\Gamma}-\alpha\right)\begin{pmatrix}(1+\Gamma)a\\-(1-\Gamma)b\\0\\0\end{pmatrix}=0.
  \qedhere
\]
\end{proof}

In Section~\ref{sec:vk} these modes enter through the Fredholm alternative, by which $\mathbb{H}\Phi=f$ is solvable in $H^1(\mathbb{R};\mathbb{R}^4)$ exactly when $f$ is orthogonal to $\ker\mathbb{H}^\dagger$. This criterion is only useful if $\mathbb{H}$ has closed range and has no zero modes beyond those of Proposition~\ref{prop:jordan-chain} and Theorem~\ref{thm:adjoint-kernel-explicit}. The next theorem confirms both properties by locating the essential spectrum and counting the decaying solutions of $\mathbb{H}\Phi=0$.

\begin{theorem}[Essential spectrum, Fredholm index zero, and kernel dimension]
\label{thm:completeness}
For all $\Gamma\in[0,1)$, $\kappa>0$, and $|\omega|<\Omega$, the linearized operators $\mathbb{H}$ and $\mathcal{L}=-\mathbb{J}\mathbb{H}$, viewed as bounded operators from $H^1(\mathbb{R};\mathbb{R}^4)$ into $L^2(\mathbb{R};\mathbb{R}^4)$, are Fredholm of index zero, with essential spectrum
\[
  \sigma_{\mathrm{ess}}(\mathcal{L})=i\bigl(-\infty,-(\Omega-|\omega|)\bigr]\cup i\bigl[\Omega-|\omega|,\infty\bigr).
\]
Here $\mathcal{L}$ is extended to the complexified spaces, $\sigma_{\mathrm{ess}}(\mathcal{L})$ denotes the set of $\lambda\in\mathbb{C}$ for which $\mathcal{L}-\lambda$ is not Fredholm of index zero, and the rest of $\sigma(\mathcal{L})$ consists of isolated eigenvalues of finite algebraic multiplicity. Moreover, no linearly independent zero modes exist beyond those of Proposition~\ref{prop:jordan-chain} and Theorem~\ref{thm:adjoint-kernel-explicit}:
\begin{equation}
  \ker\mathbb{H}=\mathrm{span}_{\mathbb{R}}\{\Phi_g,\Phi_x\},
  \qquad
  \ker\mathbb{H}^\dagger=\mathrm{span}_{\mathbb{R}}\{\Psi_g^\dagger,\Psi_x^\dagger\}.
  \label{eq:complete-kernels}
\end{equation}
\end{theorem}

The proof of this theorem can be found in Appendix~\ref{app:essential}.

%%--------------------------------------------------------------------
\section{Generalized Vakhitov--Kolokolov Criterion and Bifurcations at Zero}
\label{sec:vk}
%%--------------------------------------------------------------------

With the two kernels of Eq.~\eqref{eq:complete-kernels}, we can now determine when the algebraic multiplicity of $\lambda=0$ exceeds four and eigenvalues can bifurcate through the origin. This happens when a nontrivial linear combination of the generalized zero modes $\Phi_\omega$ and $\Phi_{\mathrm{b}}$ of Proposition~\ref{prop:jordan-chain} has a preimage $\Phi_*\in H^1(\mathbb{R};\mathbb{R}^4)$, that is, when there is a solution of
\begin{equation}
  \mathcal{L}\Phi_*=c_1\Phi_\omega+c_2\Phi_{\mathrm{b}}
  \qquad\Longleftrightarrow\qquad
  \mathbb{H}\Phi_*=\mathbb{J}(c_1\Phi_\omega+c_2\Phi_{\mathrm{b}}),
  \qquad (c_1,c_2)\neq(0,0).
  \label{eq:jordan-extension}
\end{equation}
We proceed in three steps. Subsection~\ref{subsec:solvability-factorization} reduces this condition to a $2\times 2$ solvability matrix whose determinant factors into a charge condition and a boost condition. Subsection~\ref{subsec:threshold-classification} locates the zeros of both factors. Subsection~\ref{subsec:splitting-laws} determines how eigenvalues leave $\lambda=0$ when the frequency crosses one of these zeros.

\subsection{The generalized VK criterion}
\label{subsec:solvability-factorization}

Because $\mathbb{H}:H^1\to L^2$ is Fredholm of index zero (Theorem~\ref{thm:completeness}), its range is closed and equals $(\ker\mathbb{H}^\dagger)^\perp$. Using $\ker\mathbb{H}^\dagger=\mathrm{span}_{\mathbb{R}}\{\Psi_g^\dagger,\Psi_x^\dagger\}$, Eq.~\eqref{eq:jordan-extension} admits a solution if and only if the right-hand side is orthogonal to both $\Psi_g^\dagger$ and $\Psi_x^\dagger$, that is, if and only if
\[
  M_{\mathrm{VK}}(\omega)\begin{pmatrix}c_1\\c_2\end{pmatrix}=0,
\]
where
\begin{equation}
  M_{\mathrm{VK}}(\omega):=\begin{pmatrix}
  \langle\Psi_g^\dagger,\mathbb{J}\Phi_\omega\rangle_{L^2} & \langle\Psi_g^\dagger,\mathbb{J}\Phi_{\mathrm{b}}\rangle_{L^2}\\[4pt]
  \langle\Psi_x^\dagger,\mathbb{J}\Phi_\omega\rangle_{L^2} & \langle\Psi_x^\dagger,\mathbb{J}\Phi_{\mathrm{b}}\rangle_{L^2}
  \end{pmatrix}.
  \label{eq:MVK-def}
\end{equation}
We denote the entries of its second row by
\begin{equation*}
  m_{21}(\omega):=\langle\Psi_x^\dagger,\mathbb{J}\Phi_\omega\rangle_{L^2},
  \qquad
  \mathcal{I}_{\mathrm{b}}(\omega):=\langle\Psi_x^\dagger,\mathbb{J}\Phi_{\mathrm{b}}\rangle_{L^2},
\end{equation*}
and call $\mathcal{I}_{\mathrm{b}}$ the boost integral. Since the vectors~\eqref{eq:jordan-vectors} and~\eqref{eq:adjoint-kernel-vectors} are known in closed form, the four entries of $M_{\mathrm{VK}}(\omega)$ can be calculated explicitly.

\begin{theorem}[Generalized VK criterion]
\label{thm:solvability-matrix}
For every $\Gamma\in[0,1)$, $\kappa>0$, and $|\omega|<\Omega$, the solvability matrix~\eqref{eq:MVK-def} is lower triangular,
\begin{equation}
  M_{\mathrm{VK}}(\omega)
  =\begin{pmatrix}
    \frac{1}{2}\mathcal{Q}'(\omega) & 0\\[4pt]
    \frac{\kappa^2-1}{2\kappa^2}\,\Gamma\,\mathcal{Q}(\omega) & \mathcal{I}_{\mathrm{b}}(\omega)
  \end{pmatrix},
  \label{eq:MVK-explicit}
\end{equation}
where
\begin{equation}
  \mathcal{I}_{\mathrm{b}}(\omega)
  =\frac{\omega}{2}\mathcal{Q}(\omega)+\frac{\kappa}{\kappa+1}\alpha^{\kappa+1}B_\kappa(\omega).
  \label{eq:Ib-formula}
\end{equation}
Consequently, $\det M_{\mathrm{VK}}(\omega)=\frac{1}{2}\mathcal{Q}'(\omega)\,\mathcal{I}_{\mathrm{b}}(\omega)$, and the generalized zero eigenspace of $\mathcal{L}$ extends beyond algebraic multiplicity four if and only if
\begin{equation}
  \mathcal{Q}'(\omega)=0\quad\text{or}\quad\mathcal{I}_{\mathrm{b}}(\omega)=0.
  \label{eq:detMVK-factored}
\end{equation}
\end{theorem}

The proof of this theorem can be found in Appendix~\ref{app:solvability}.

\begin{remark}
\label{rem:vk-scope}
Theorem~\ref{thm:solvability-matrix} gives two conditions with different physical origins. We call $\mathcal{Q}'(\omega)=0$ the charge condition. It comes from the $U(1)$ phase symmetry and extends the classical Vakhitov--Kolokolov condition. We call $\mathcal{I}_{\mathrm{b}}(\omega)=0$ the boost condition, because it comes from Lorentz covariance. Together they form the generalized VK criterion.

In the conservative limit $\Gamma=0$ ($\Omega=\alpha=1$), comparison with Proposition~\ref{prop:stationary-observables} shows that the boost condition reduces to the vanishing of the soliton energy, which is the condition found by Berkolaiko, Comech, and Sukhtayev~\cite{BerkolaikoComechSukhtayev2015} (see also~\cite{BoussaidComech2019,JacobsKhareCooper2026}). With gain and loss this equivalence is lost, because Eqs.~\eqref{eq:stationary-HP-general} and~\eqref{eq:Ib-formula} give
\[
  H_\kappa=2\,\mathcal{I}_{\mathrm{b}}(\omega)+\frac{\Gamma^2}{\Omega^2}\,\omega\,\mathcal{Q}(\omega).
\]
Note also that, as in other non-self-adjoint or indefinite Dirac systems, nonzero-frequency oscillatory instabilities (eigenvalue quartets $\{\pm\lambda,\pm\lambda^*\}$) can arise away from $\lambda=0$~\cite{BarashenkovPelinovskyZemlyanaya1998,BarashenkovZemlyanaya2000} and are not ruled out by $\det M_{\mathrm{VK}}(\omega)\neq 0$ alone.
\end{remark}

\subsection{Classification of the charge and boost thresholds}
\label{subsec:threshold-classification}

Theorem~\ref{thm:solvability-matrix} reduces the zero-eigenvalue thresholds to the zeros of $\mathcal{Q}'(\omega)$ and $\mathcal{I}_{\mathrm{b}}(\omega)$. Both functions depend on three parameters, $\Gamma$, $\kappa$, and $\omega$, but the dependence on $\Gamma$ can be removed by measuring the frequency relative to the gap. Solitons exist for $|\omega|<\Omega$, and the half-width $\Omega=\sqrt{1-\Gamma^2}$ of the gap shrinks as gain and loss grow. We therefore introduce the normalized frequency
\[
  \nu:=\frac{\omega}{\Omega}\in(-1,1).
\]
Written in this variable, the soliton profile~\eqref{eq:b-explicit} depends on gain and loss only through a constant amplitude factor and through the length scale $1/\Omega$, while its shape depends on $\nu$ and $\kappa$ alone. Since $\mathcal{Q}$ and $\mathcal{I}_{\mathrm{b}}$ are built from integrals of powers of $b$, they inherit this structure. Proposition~\ref{prop:sigma-formulas} in Appendix~\ref{app:hypergeometric} shows that $\mathcal{Q}'$ and $\mathcal{I}_{\mathrm{b}}$ factor into a nonvanishing prefactor, built from powers of $\Omega$ and of $1-\nu^2$, times a function of $\nu$ and $\kappa$ only.

Since the prefactors never vanish, the equations $\mathcal{Q}'=0$ and $\mathcal{I}_{\mathrm{b}}=0$ reduce to equations in $\nu$ that do not involve $\Gamma$ explicitly. Their roots $\nu_{\mathrm{q}}(\kappa)$ and $\nu_{\mathrm{b}}(\kappa)$, when they exist, are fixed numbers for each exponent, and in the original frequency they give the thresholds
\begin{equation}
  \omega_{\mathrm{q,b}}(\Gamma;\kappa)=\nu_{\mathrm{q,b}}(\kappa)\sqrt{1-\Gamma^2}.
  \label{eq:scaling-law}
\end{equation}
Gain and loss therefore do not move the thresholds relative to the gap, but only rescale them with its width. It suffices to classify the roots in $\nu$ for each $\kappa>0$, and we do so first for the charge condition $\mathcal{Q}'(\omega)=0$ and then for the boost condition $\mathcal{I}_{\mathrm{b}}(\omega)=0$.

\begin{theorem}[Classification of the charge threshold $\mathcal{Q}'(\omega)=0$]
\label{thm:vk-classification}
On the soliton existence interval $|\omega|<\Omega=\sqrt{1-\Gamma^2}$ ($\nu=\omega/\Omega\in(-1,1)$) with $\Gamma\in[0,1)$:
\begin{enumerate}
  \item[(i)] \emph{Exponents $0<\kappa\le 2$:} $\mathcal{Q}'(\omega)<0$ everywhere on $(-\Omega,\Omega)$, so no charge threshold exists.
  \item[(ii)] \emph{Exponents $\kappa>2$:} There exists a unique $\nu_{\mathrm{q}}(\kappa)\in(0,1)$ satisfying $\mathcal{Q}'(\omega)=0$, which obeys the \emph{a priori} bound
  \begin{equation}
    0<\nu_{\mathrm{q}}(\kappa)<\frac{1}{\kappa-1}
    \label{eq:nuVK-bound}
  \end{equation}
  and gives the charge threshold $\omega_{\mathrm{q}}(\Gamma;\kappa)=\nu_{\mathrm{q}}(\kappa)\sqrt{1-\Gamma^2}$.
\end{enumerate}
\end{theorem}

The boost condition, by contrast, gives a threshold at negative frequency, and it does so for every $\kappa\neq 1$.

\begin{theorem}[Classification of the boost threshold $\mathcal{I}_{\mathrm{b}}(\omega)=0$]
\label{thm:boost-classification}
On the soliton existence interval $|\omega|<\Omega=\sqrt{1-\Gamma^2}$ ($\nu=\omega/\Omega\in(-1,1)$) with $\Gamma\in[0,1)$:
\begin{enumerate}
  \item[(i)] \emph{Cubic integrable case ($\kappa=1$):} $\mathcal{I}_{\mathrm{b}}(\omega)>0$ for all $\omega\in(-\Omega,\Omega)$, so no boost threshold exists.
  \item[(ii)] \emph{Nonnegative frequencies ($\omega\ge 0$):} For every $\kappa>0$, $\mathcal{I}_{\mathrm{b}}(\omega)>0$ on $[0,\Omega)$, so Eq.~\eqref{eq:detMVK-factored} reduces to the charge condition $\mathcal{Q}'(\omega)=0$.
  \item[(iii)] \emph{Negative frequencies for non-cubic powers ($\kappa>0$, $\kappa\neq 1$):} There exists a unique $\nu_{\mathrm{b}}(\kappa)\in(-1,0)$ satisfying $\mathcal{I}_{\mathrm{b}}(\omega)=0$, which gives the boost threshold $\omega_{\mathrm{b}}(\Gamma;\kappa)=\nu_{\mathrm{b}}(\kappa)\sqrt{1-\Gamma^2}$.
\end{enumerate}
\end{theorem}

The proofs of Theorems~\ref{thm:vk-classification} and~\ref{thm:boost-classification} can be found in Appendix~\ref{app:hypergeometric}.

\begin{figure}[htb]
  \centering
  \includegraphics[width=\textwidth]{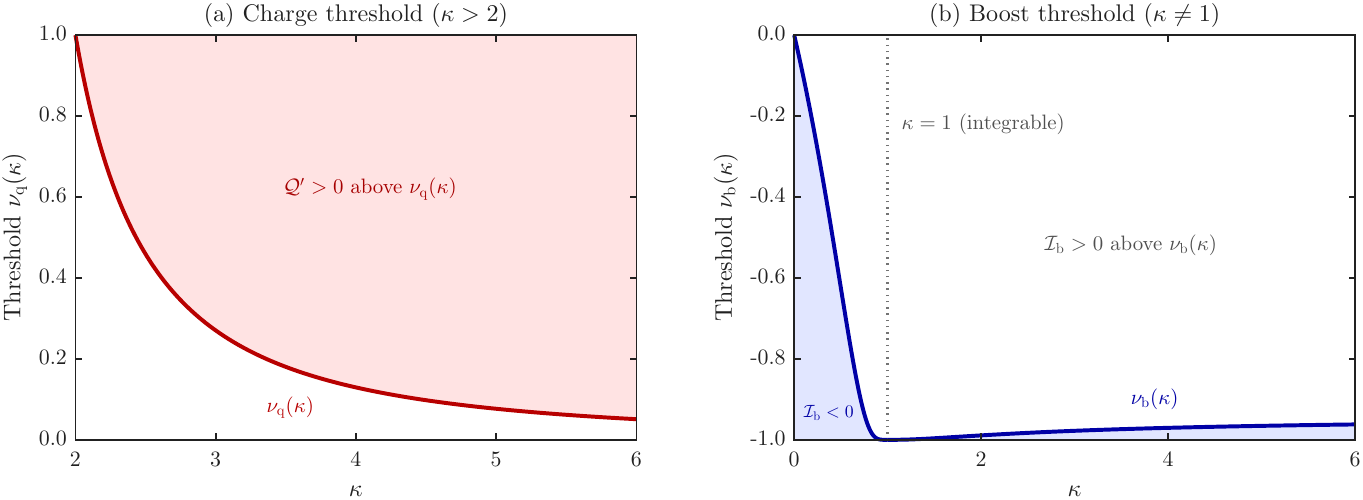}
  \caption{Zero-eigenvalue stability thresholds as functions of the exponent $\kappa$ in normalized frequency $\nu=\omega/\Omega$. (a) Charge threshold $\nu_{\mathrm{q}}(\kappa)$ for $\kappa>2$ (red curve), approaching $\nu=1$ as $\kappa\to 2$, with the shaded region $\nu>\nu_{\mathrm{q}}(\kappa)$ marking $\mathcal{Q}'>0$. (b) Boost threshold $\nu_{\mathrm{b}}(\kappa)$ for $\kappa\neq 1$ (blue curve), touching the lower gap edge $\nu=-1$ as $\kappa\to 1$ (dotted line), with the shaded region $\nu<\nu_{\mathrm{b}}(\kappa)$ marking $\mathcal{I}_{\mathrm{b}}<0$.}
  \label{fig:threshold-curves}
\end{figure}

By Theorems~\ref{thm:vk-classification} and~\ref{thm:boost-classification}, the integrable cubic case $\kappa=1$ is the only one without zero-eigenvalue thresholds. At $\Gamma=0$, the thresholds $\nu_{\mathrm{q}}(\kappa)$ and $\nu_{\mathrm{b}}(\kappa)$ coincide with the conservative charge and zero-energy thresholds recently analyzed in closed form in Ref.~\cite{JacobsKhareCooper2026}. By the scaling law~\eqref{eq:scaling-law}, gain and loss only multiply the threshold frequencies by the common factor $\Omega=\sqrt{1-\Gamma^2}$. Table~\ref{tab:classification} collects the results of Theorems~\ref{thm:soliton},~\ref{thm:vk-classification}, and~\ref{thm:boost-classification}, including the formal range $\kappa\le 0$, and Fig.~\ref{fig:threshold-curves} shows both thresholds. Together they give all the parameter values at which $\det M_{\mathrm{VK}}(\omega)$ vanishes and the algebraic multiplicity of $\lambda=0$ exceeds four.

\begin{table}[htb]
  \centering
  \caption{Classification of the exponentially localized solitons ($|\omega|<\Omega=\sqrt{1-\Gamma^2}$, $\nu=\omega/\Omega$) and of the roots of $\det M_{\mathrm{VK}}(\omega)=0$.}
  \label{tab:classification}
  \vskip 0.5em
  {\small
  \begin{tabular}{@{}llll@{}}
    \toprule
    Exponent & Soliton existence & Charge threshold ($\mathcal{Q}'=0$) & Boost threshold ($\mathcal{I}_{\mathrm{b}}=0$) \\
    \midrule
    $\kappa\le 0$ & None & --- & --- \\
    $0<\kappa<1$ & All $\nu\in(-1,1)$ & None & Unique $\nu_{\mathrm{b}}(\kappa)\in(-1,0)$ \\
    $\kappa=1$ (cubic) & All $\nu\in(-1,1)$ & None & None \\
    $1<\kappa\le 2$ & All $\nu\in(-1,1)$ & None & Unique $\nu_{\mathrm{b}}(\kappa)\in(-1,0)$ \\
    $\kappa>2$ & All $\nu\in(-1,1)$ & Unique $\nu_{\mathrm{q}}(\kappa)\in\bigl(0,\tfrac{1}{\kappa-1}\bigr)$ & Unique $\nu_{\mathrm{b}}(\kappa)\in(-1,0)$ \\
    \bottomrule
  \end{tabular}}
\end{table}

\subsection{Lyapunov--Schmidt reduction and eigenvalue splitting laws}
\label{subsec:splitting-laws}

The criterion locates the thresholds but does not say on which side the solitons are unstable. To find out, we follow the small eigenvalues near $\lambda=0$ with a Lyapunov--Schmidt reduction, which yields leading-order splitting laws for $\lambda^2(\omega)$ at both thresholds.

Throughout this subsection, we fix the soliton center at $x_0=0$ with $\beta_0\in\mathbb{R}$ independent of $\omega$, as in Proposition~\ref{prop:jordan-chain}. Although $\mathbb{H}$ is not self-adjoint when $\Gamma\neq 0$, the operator $\mathcal{L}=-\mathbb{J}\mathbb{H}$ has a reversibility symmetry, which combines a spatial reflection with a change of sign of the first two components.

\begin{lemma}[Fourfold spectral symmetry]
\label{lem:parity-symmetry}
Define the unitary self-adjoint involution $S_{\mathrm{par}}$ on $L^2(\mathbb{R};\mathbb{C}^4)$ by
\begin{equation}
  (S_{\mathrm{par}}\Phi)(x):=\begin{pmatrix}-I_2 & 0\\ 0 & I_2\end{pmatrix}\Phi(-x),
  \label{eq:Spar-def}
\end{equation}
which leaves $H^1(\mathbb{R};\mathbb{C}^4)$ and $H^1(\mathbb{R};\mathbb{R}^4)$ invariant. Then
\begin{equation}
  S_{\mathrm{par}}\mathbb{H}=\mathbb{H}S_{\mathrm{par}},
  \qquad
  S_{\mathrm{par}}\mathbb{J}=-\mathbb{J}S_{\mathrm{par}},
  \qquad
  S_{\mathrm{par}}\mathcal{L}=-\mathcal{L}S_{\mathrm{par}}.
  \label{eq:Spar-L}
\end{equation}
Consequently, for all $\Gamma\in[0,1)$ and $\kappa>0$, the spectrum $\sigma(\mathcal{L})$ is invariant under both complex conjugation and reflection through the origin, forming symmetric quartets $\{\pm\lambda,\pm\lambda^*\}$ away from the coordinate axes.
\end{lemma}

The proof of this lemma can be found in Appendix~\ref{app:ls}. The anticommutation $S_{\mathrm{par}}\mathcal{L}=-\mathcal{L}S_{\mathrm{par}}$ also makes the small-eigenvalue problem near $\lambda=0$ depend on $\lambda$ only through $\lambda^2$. To track small nonzero eigenvalues $\lambda\in\mathbb{C}$, we complexify the function spaces and use the Hermitian inner product $\langle\Phi,\Psi\rangle_{L^2}:=\int_{\mathbb{R}}(\Phi^*)^T\Psi\,dx$. By Theorem~\ref{thm:completeness}, $\ker\mathbb{H}=\mathrm{span}_{\mathbb{C}}\{\Phi_g,\Phi_x\}$ and $\mathbb{H}:H^1(\mathbb{R};\mathbb{C}^4)\to L^2(\mathbb{R};\mathbb{C}^4)$ has closed range $\mathrm{ran}\,\mathbb{H}=(\ker\mathbb{H}^\dagger)^\perp$. We denote by $\Pi^\perp$ the $L^2$-orthogonal projection onto $\mathrm{ran}\,\mathbb{H}$.

Theorem~\ref{thm:ls-reduction} below reduces the search for small eigenvalues to a $2\times 2$ matrix equation. Its leading term is the solvability matrix $M_{\mathrm{VK}}$ of Theorem~\ref{thm:solvability-matrix}, built from the generalized modes $\Phi_\omega$ and $\Phi_{\mathrm{b}}$. The next correction requires continuing the Jordan chain of Proposition~\ref{prop:jordan-chain} by two further steps. Starting from $\Phi_\omega$ and $\Phi_{\mathrm{b}}$, we define the auxiliary functions $\Xi_g,\Xi_x,\Upsilon_g,\Upsilon_x\in H^1(\mathbb{R};\mathbb{C}^4)$, orthogonal to $\ker\mathbb{H}$, by
\begin{equation}
  \mathbb{H}\Xi_g=\Pi^\perp\mathbb{J}\Phi_\omega,
  \quad
  \mathbb{H}\Upsilon_g=\mathbb{J}\Xi_g,
  \qquad\text{and}\qquad
  \mathbb{H}\Xi_x=\Pi^\perp\mathbb{J}\Phi_{\mathrm{b}},
  \quad
  \mathbb{H}\Upsilon_x=\mathbb{J}\Xi_x.
  \label{eq:auxiliary-chain}
\end{equation}
These equations have unique solutions orthogonal to $\ker\mathbb{H}$ (Appendix~\ref{app:ls}). The last functions of each chain, $\Upsilon_g$ and $\Upsilon_x$, enter Theorem~\ref{thm:ls-reduction} through the first-order correction
\begin{equation}
  M^{(1)}(\omega)
  =\begin{pmatrix}
    \mu_{11}(\omega) & \mu_{12}(\omega)\\[4pt]
    \mu_{21}(\omega) & \mu_{22}(\omega)
  \end{pmatrix}
  :=\begin{pmatrix}
    \langle\Psi_g^\dagger,\mathbb{J}\Upsilon_g\rangle_{L^2} & \langle\Psi_g^\dagger,\mathbb{J}\Upsilon_x\rangle_{L^2}\\[4pt]
    \langle\Psi_x^\dagger,\mathbb{J}\Upsilon_g\rangle_{L^2} & \langle\Psi_x^\dagger,\mathbb{J}\Upsilon_x\rangle_{L^2}
  \end{pmatrix}.
  \label{eq:M1-def}
\end{equation}

\begin{theorem}[Lyapunov--Schmidt reduction near $\lambda=0$]
\label{thm:ls-reduction}
Fix $\Gamma\in[0,1)$, $\kappa>0$, and $\omega_0\in(-\Omega,\Omega)$. There exist $\delta_0>0$ and $\lambda_0>0$ such that the following holds for every $\omega\in(\omega_0-\delta_0,\omega_0+\delta_0)$.
\begin{enumerate}
  \item[(i)] A nonzero $\lambda\in\mathbb{C}$ with $|\lambda|<\lambda_0$ is an eigenvalue of Eq.~\eqref{eq:spectral-problem} if and only if $\mathcal{M}(\omega,\lambda^2)\,\mathbf{c}=0$ for some nonzero $\mathbf{c}\in\mathbb{C}^2$. Here $\mathcal{M}$ is the $2\times 2$ matrix series
  \begin{equation}
    \mathcal{M}(\omega,\lambda^2)=\sum_{k=0}^\infty \lambda^{2k}M^{(k)}(\omega)
    =M_{\mathrm{VK}}(\omega)+\lambda^2 M^{(1)}(\omega)+O(\lambda^4),
    \label{eq:LS-matrix-series}
  \end{equation}
  which converges in norm and depends smoothly on $\omega$ and analytically on $\lambda^2$. Its first two terms are the solvability matrix~\eqref{eq:MVK-explicit} and the matrix~\eqref{eq:M1-def}.
  \item[(ii)] Equivalently, the small nonzero eigenvalues are the roots of the scalar bifurcation equation $F(\omega,\lambda^2):=\det\mathcal{M}(\omega,\lambda^2)=0$, whose expansion in $\lambda^2$ is
  \begin{equation}
    F(\omega,\lambda^2)
    =\frac{1}{2}\mathcal{Q}'\,\mathcal{I}_{\mathrm{b}}
    +\lambda^2\Bigl[\mathcal{I}_{\mathrm{b}}\,\mu_{11}-m_{21}\,\mu_{12}+\frac{1}{2}\mathcal{Q}'\,\mu_{22}\Bigr]
    +O(\lambda^4),
    \label{eq:scalar-bifurcation}
  \end{equation}
  with all coefficients evaluated at $\omega$.
\end{enumerate}
\end{theorem}

The proof of this theorem can be found in Appendix~\ref{app:ls}. At $\lambda=0$ the bifurcation equation reduces to $\det M_{\mathrm{VK}}(\omega)=0$, the generalized VK criterion of Theorem~\ref{thm:solvability-matrix}. Near each simple root of this determinant from Theorems~\ref{thm:vk-classification} and~\ref{thm:boost-classification}, the $\lambda^2$ term decides how the eigenvalues leave the origin, which yields explicit leading-order splitting laws for $\lambda^2(\omega)$ on both threshold branches.

\begin{theorem}[Leading-order eigenvalue splitting at $\omega_{\mathrm{q}}$ and $\omega_{\mathrm{b}}$]
\label{thm:splitting-laws}
Assume $\Gamma\in[0,1)$ and $\kappa>0$.
\begin{enumerate}
  \item[(i)] \emph{Charge threshold ($\kappa>2$, $\omega_{\mathrm{q}}(\Gamma;\kappa)>0$):} One has $\mathcal{Q}''(\omega_{\mathrm{q}})>0$ and $\mathcal{I}_{\mathrm{b}}(\omega_{\mathrm{q}})>0$. At $\omega=\omega_{\mathrm{q}}$ we introduce the effective generalized mode
  \begin{equation}
    \Phi_{\mathrm{eff}}:=\Phi_\omega-\frac{m_{21}(\omega_{\mathrm{q}})}{\mathcal{I}_{\mathrm{b}}(\omega_{\mathrm{q}})}\Phi_{\mathrm{b}},
    \label{eq:Phieff-def}
  \end{equation}
  let $\Phi_2^{\mathrm{q}},\Phi_3^{\mathrm{q}}\in H^1(\mathbb{R};\mathbb{R}^4)$, orthogonal to $\ker\mathbb{H}$, solve
  \begin{equation}
    \mathbb{H}\Phi_2^{\mathrm{q}}=\mathbb{J}\Phi_{\mathrm{eff}},
    \qquad
    \mathbb{H}\Phi_3^{\mathrm{q}}=\mathbb{J}\Phi_2^{\mathrm{q}},
    \label{eq:VK-chain-3}
  \end{equation}
  and define the bifurcation coefficient
  \[
    D_{\mathrm{q}}(\omega_{\mathrm{q}}):=-\langle\Psi_g^\dagger,\mathbb{J}\Phi_3^{\mathrm{q}}\rangle_{L^2}\in\mathbb{R}.
  \]
  If $D_{\mathrm{q}}(\omega_{\mathrm{q}})\neq 0$, there exists a unique smooth branch $\lambda^2(\omega)$ near $(\omega_{\mathrm{q}},0)$ obeying
  \begin{equation}
    \lambda^2(\omega)
    =\frac{\mathcal{Q}'(\omega)}{2\,D_{\mathrm{q}}(\omega_{\mathrm{q}})}+O\bigl((\omega-\omega_{\mathrm{q}})^2\bigr)
    =\frac{\mathcal{Q}''(\omega_{\mathrm{q}})}{2\,D_{\mathrm{q}}(\omega_{\mathrm{q}})}(\omega-\omega_{\mathrm{q}})+O\bigl((\omega-\omega_{\mathrm{q}})^2\bigr).
    \label{eq:VK-splitting}
  \end{equation}
  \item[(ii)] \emph{Boost threshold ($\kappa\neq 1$, $\omega_{\mathrm{b}}(\Gamma;\kappa)<0$):} One has $\mathcal{I}_{\mathrm{b}}'(\omega_{\mathrm{b}})>0$ and $\mathcal{Q}'(\omega_{\mathrm{b}})<0$. At $\omega=\omega_{\mathrm{b}}$ we introduce the effective adjoint mode
  \begin{equation}
    \Psi_{\mathrm{eff}}^\dagger:=\Psi_x^\dagger-\frac{2m_{21}(\omega_{\mathrm{b}})}{\mathcal{Q}'(\omega_{\mathrm{b}})}\Psi_g^\dagger,
    \label{eq:Db-def}
  \end{equation}
  let $\Phi_2^{\mathrm{b}},\Phi_3^{\mathrm{b}}\in H^1(\mathbb{R};\mathbb{R}^4)$, orthogonal to $\ker\mathbb{H}$, solve
  \begin{equation}
    \mathbb{H}\Phi_2^{\mathrm{b}}=\mathbb{J}\Phi_{\mathrm{b}},
    \qquad
    \mathbb{H}\Phi_3^{\mathrm{b}}=\mathbb{J}\Phi_2^{\mathrm{b}},
    \label{eq:boost-chain-3}
  \end{equation}
  and define the bifurcation coefficient
  \[
    D_{\mathrm{b}}(\omega_{\mathrm{b}}):=\langle\Psi_{\mathrm{eff}}^\dagger,\mathbb{J}\Phi_3^{\mathrm{b}}\rangle_{L^2}\in\mathbb{R}.
  \]
  If $D_{\mathrm{b}}(\omega_{\mathrm{b}})\neq 0$, there exists a unique smooth branch $\lambda^2(\omega)$ near $(\omega_{\mathrm{b}},0)$ obeying
  \begin{equation}
    \lambda^2(\omega)
    =-\frac{\mathcal{I}_{\mathrm{b}}(\omega)}{D_{\mathrm{b}}(\omega_{\mathrm{b}})}+O\bigl((\omega-\omega_{\mathrm{b}})^2\bigr)
    =-\frac{\mathcal{I}_{\mathrm{b}}'(\omega_{\mathrm{b}})}{D_{\mathrm{b}}(\omega_{\mathrm{b}})}(\omega-\omega_{\mathrm{b}})+O\bigl((\omega-\omega_{\mathrm{b}})^2\bigr).
    \label{eq:boost-splitting}
  \end{equation}
\end{enumerate}
\end{theorem}

The proof of this theorem can be found in Appendix~\ref{app:ls}.

\begin{remark}[Sign rule]
\label{rem:sign-rule-conservative}
When $D_{\mathrm{q}}(\omega_{\mathrm{q}})>0$ and $D_{\mathrm{b}}(\omega_{\mathrm{b}})>0$, Eqs.~\eqref{eq:VK-splitting} and~\eqref{eq:boost-splitting} can be combined into a single rule, given by the sign of
\[
  \det M_{\mathrm{VK}}(\omega)=\frac{1}{2}\mathcal{Q}'(\omega)\,\mathcal{I}_{\mathrm{b}}(\omega).
\]
Setting $\nu_{\mathrm{q}}(\kappa):=1$ for $0<\kappa\le 2$ and $\nu_{\mathrm{b}}(1):=-1$, we call
\begin{equation}
  \nu_{\mathrm{b}}(\kappa)<\nu<\nu_{\mathrm{q}}(\kappa)
  \label{eq:vk-boost-window}
\end{equation}
the generalized-VK-stable window, which covers the entire gap in the integrable cubic case $\kappa=1$. Inside it, $\mathcal{Q}'<0$ and $\mathcal{I}_{\mathrm{b}}>0$, so $\det M_{\mathrm{VK}}(\omega)<0$ and the zero eigenvalue keeps algebraic multiplicity four. Just inside the window, near either threshold, the pair that bifurcates from $\lambda=0$ is purely imaginary, $\lambda^2<0$.

Outside the window, that is, for $\nu>\nu_{\mathrm{q}}$ ($\kappa>2$) or $\nu<\nu_{\mathrm{b}}$ ($\kappa\neq 1$), the sign changes to $\det M_{\mathrm{VK}}(\omega)>0$. Near each threshold there is a real pair $\pm\lambda$, one unstable and one stable, with $|\lambda|\propto|\omega-\omega_{\mathrm{q,b}}|^{1/2}$.
\end{remark}

%%--------------------------------------------------------------------
\section{Numerical Spectral Analysis and Global Stability Diagrams}
\label{sec:numerics}
%%--------------------------------------------------------------------

Two questions remain: the signs of $D_{\mathrm{q}}$ and $D_{\mathrm{b}}$, and whether complex eigenvalues appear inside the window~\eqref{eq:vk-boost-window}. Since $\mathbb{H}$ is indefinite and, for $\Gamma\neq 0$, not self-adjoint, variational methods do not provide an answer, and we study both questions numerically.

\subsection{Numerical method}
\label{subsec:L-discretization}

The coefficients and part of the spectrum are calculated with the same spatial discretization of the real linearized operator $\mathcal{L}=-\mathbb{J}\mathbb{H}$ from Section~\ref{sec:linearization}. We truncate space to $[-L,L]$ with $L=18/\varepsilon$, where $\varepsilon=\sqrt{\Omega^2-\omega^2}$ is the soliton decay rate from Theorem~\ref{thm:soliton}. At the domain edges the soliton tails are negligibly small, of order $e^{-18}$, and we place Chebyshev--Lobatto collocation nodes~\cite{Trefethen2000} clustered around the soliton core $x=0$ via a hyperbolic-sine coordinate map~\cite{TeeTrefethen2006}. Because $\mathcal{L}$ is a four-component first-order hyperbolic operator in which $u$ propagates leftward and $v$ propagates rightward, well-posedness requires setting the incoming characteristic components to zero at each boundary,
\[
  p_1=q_1=0\ \text{at}\ x=+L,
  \qquad
  p_2=q_2=0\ \text{at}\ x=-L,
\]
while leaving the outgoing components free. Eliminating these four inflow unknowns produces a real matrix representation of $\mathcal{L}$.

The coefficients $D_{\mathrm{q}}$ and $D_{\mathrm{b}}$ of Theorem~\ref{thm:splitting-laws} can be obtained without solving an eigenvalue problem. Using $\mathcal{L}=-\mathbb{J}\mathbb{H}$, we write the two-step Jordan chains~\eqref{eq:VK-chain-3} and~\eqref{eq:boost-chain-3} as the linear systems
\begin{equation}
  \mathcal{L}\Phi_2^{\mathrm{q}}=\Phi_{\mathrm{eff}},
  \quad
  \mathcal{L}\Phi_3^{\mathrm{q}}=\Phi_2^{\mathrm{q}},
  \qquad\qquad
  \mathcal{L}\Phi_2^{\mathrm{b}}=\Phi_{\mathrm{b}},
  \quad
  \mathcal{L}\Phi_3^{\mathrm{b}}=\Phi_2^{\mathrm{b}},
  \label{eq:L-jordan-chain}
\end{equation}
with kernels
\[
  \ker\mathcal{L}=\mathrm{span}_{\mathbb{R}}\{\Phi_g,\Phi_x\},
  \qquad
  \ker\mathcal{L}^\dagger=\mathrm{span}_{\mathbb{R}}\{\mathbb{J}\Psi_g^\dagger,\mathbb{J}\Psi_x^\dagger\}.
\]
Because of this kernel, the discretized $\mathcal{L}$ is singular. We therefore solve each system in Eqs.~\eqref{eq:L-jordan-chain} in bordered form~\cite{Govaerts2000}. Two extra rows impose the orthogonality of the solution to $\Phi_g$ and $\Phi_x$, and two extra columns along $\mathbb{J}\Psi_g^\dagger$ and $\mathbb{J}\Psi_x^\dagger$ complete the range of the operator, which makes the enlarged matrix invertible. The coefficients of these columns vanish when the solvability conditions hold, so their size measures the discretization error. Inner products use Clenshaw--Curtis quadrature weights~\cite{Trefethen2000}.

The coefficients then follow directly from
\[
  D_{\mathrm{q}}(\omega_{\mathrm{q}})=-\langle\Psi_g^\dagger,\mathbb{J}\Phi_3^{\mathrm{q}}\rangle_{L^2},
  \qquad
  D_{\mathrm{b}}(\omega_{\mathrm{b}})=\langle\Psi_{\mathrm{eff}}^\dagger,\mathbb{J}\Phi_3^{\mathrm{b}}\rangle_{L^2},
\]
and are checked by grid refinement.

Determining the full complex spectrum away from $\lambda=0$ is more difficult, because outgoing continuous-spectrum waves ($|\mathrm{Im}\,\lambda|\ge\Omega-|\omega|$) reflect from the artificial boundaries at $\pm L$ and produce spurious eigenvalues with small nonzero real parts. The effect of truncating the domain on the spectrum is analyzed in Ref.~\cite{SandstedeScheel2000}, and direct numerical studies of stability can be found in Refs.~\cite{ShaoEtAl2014,Lakoba2018}. To avoid the spurious eigenvalues, we combine two stages.

\emph{Stage~1 (absorbing sponge layer).} To suppress boundary reflections without disturbing the soliton core, we replace $\mathcal{L}$ by $\mathcal{L}-d(x)\,I_4$ with a smooth quadratic damping buffer~\cite{IsraeliOrszag1981} turned on outside $x_{\mathrm{in}}=0.55L$,
\begin{equation}
  d(x) := d_0\left(\max\!\left\{0,\,\frac{|x|-x_{\mathrm{in}}}{L-x_{\mathrm{in}}}\right\}\right)^2,
  \label{eq:sponge-def}
\end{equation}
where $d_0\in\{0.35\Omega,0.70\Omega\}$ scales with the spectral gap. The layer starts where the soliton amplitude has already decayed to $O(e^{-10})$, so it does not alter the soliton core. Extended modes spend much of their amplitude inside the layer and are shifted into $\mathrm{Re}\,\lambda<0$, whereas a localized unstable mode barely reaches it and its eigenvalue hardly changes. We therefore run the calculation with both damping strengths and keep only the eigenvalues that agree.

\emph{Stage~2 (Evans function).} Stage~1 loses accuracy close to an oscillatory threshold. As $\mathrm{Re}\,\lambda\to 0^+$, the unstable eigenfunctions broaden, reach the damping layer, and feel the finite domain. Stage~2 avoids this problem by working on the whole real line with the Evans function~\cite{KapitulaPromislow2013,AlexanderGardnerJones1990,Sandstede2002}, which was already used in Ref.~\cite{DerksGottwald2005} to detect oscillatory instabilities of gap solitons.

The idea is that an eigenfunction must decay at both ends of the line. For a given $\lambda$, we take the solutions of $(\mathcal{L}-\lambda I_4)\Phi=0$ that decay as $x\to-\infty$ and those that decay as $x\to+\infty$, and integrate both families numerically up to $x=0$. The Evans function is the determinant formed at $x=0$ by the two families. It vanishes exactly when some solution decays at both ends, that is, when $\lambda$ is an eigenvalue. The unstable eigenvalues are therefore the zeros of the Evans function in $\mathrm{Re}\,\lambda>0$.

To find these zeros without initial guesses, we first count them. The Evans function is analytic in $\mathrm{Re}\,\lambda>0$, so by the argument principle~\cite{Brin2001} the number of zeros inside a closed contour equals the number of turns $W$ that the function makes around the origin as $\lambda$ runs once along the contour. We take as contour the boundary of the box
\begin{equation}
  5\times 10^{-5}\,\Omega<\mathrm{Re}\,\lambda<0.8\,\Omega,
  \qquad
  |\mathrm{Im}\,\lambda|<4.5\,\Omega,
  \label{eq:count-box}
\end{equation}
and classify the soliton as unstable when $W>0$. The lower bound $5\times 10^{-5}\,\Omega$ is thus the detection threshold of the stability maps. Only for $\kappa=0.90$, where the instability is much weaker, do we lower it to $10^{-5}\,\Omega$. Each eigenvalue counted in the box is then located by secant iteration and confirmed by a second count on a small circle around it, which must give exactly one zero. On a coarser grid of parameters, we also extended the count up to $|\mathrm{Im}\,\lambda|=12\,\Omega$ and found no further unstable eigenvalues.

This count is reliable only if the Evans function is accurate and well sampled along the whole contour. The delicate part is the left side of the box, which runs at a distance of only $5\times 10^{-5}\,\Omega$ from the imaginary axis and passes close to the origin, to the edges of the continuous spectrum, and to the internal modes of the soliton.

At the origin the difficulty is the eigenvalue $\lambda=0$ itself. It is always present because of the symmetries and does not signal any instability. However, it is a multiple zero of the Evans function, and a small integration error splits it into several simple zeros scattered around the origin. Some of them fall in $\mathrm{Re}\,\lambda>0$ and would be counted as unstable eigenvalues. To avoid this, we leave out of the box a small disc around the origin. Its radius is $0.08\,\Omega$, increased to $0.15\,\Omega$ when $\nu$ lies close to $\nu_{\mathrm{b}}$ or $\nu_{\mathrm{q}}$, where another pair of eigenvalues approaches the origin and the splitting is larger.

The disc could also hide a weak instability, so we examine separately the roots found inside it. A spurious root moves toward the origin as the integration step is reduced, whereas a true eigenvalue stays in place. We therefore keep a root only if it moves by less than $10\%$ of its modulus when the step is divided by four. As an independent confirmation, Stage~1 must also find it on two domain sizes. Near $\nu_{\mathrm{b}}$ and $\nu_{\mathrm{q}}$ some spurious roots can lie slightly outside the disc, and there we apply the step test to every root with $|\lambda|<0.35\,\Omega$.

Farther from the origin the Evans function is accurate, and the difficulty is how fast it varies. Its phase turns quickly near the edges $\pm i(\Omega\pm|\omega|)$ of the continuous spectrum, which are its branch points, and near purely imaginary internal modes. If the contour is sampled too coarsely there, a turn can be missed and $W$ comes out wrong. We therefore place more points around the branch points and compare $W$ with the number of zeros found by the secant iteration. Whenever $W$ is larger, we repeat the count with a denser left side, and we do the same at the two grid points that bracket each band edge. The only frequency left out of the parameter grid is $\nu=0$, where the branch points merge in pairs at $\pm i\Omega$.

\subsection{Signs of \texorpdfstring{$D_{\mathrm{q}}$}{D\_q} and \texorpdfstring{$D_{\mathrm{b}}$}{D\_b}}
\label{subsec:D-global-sign}

\begin{figure}[htb]
  \centering
  \includegraphics[width=\textwidth]{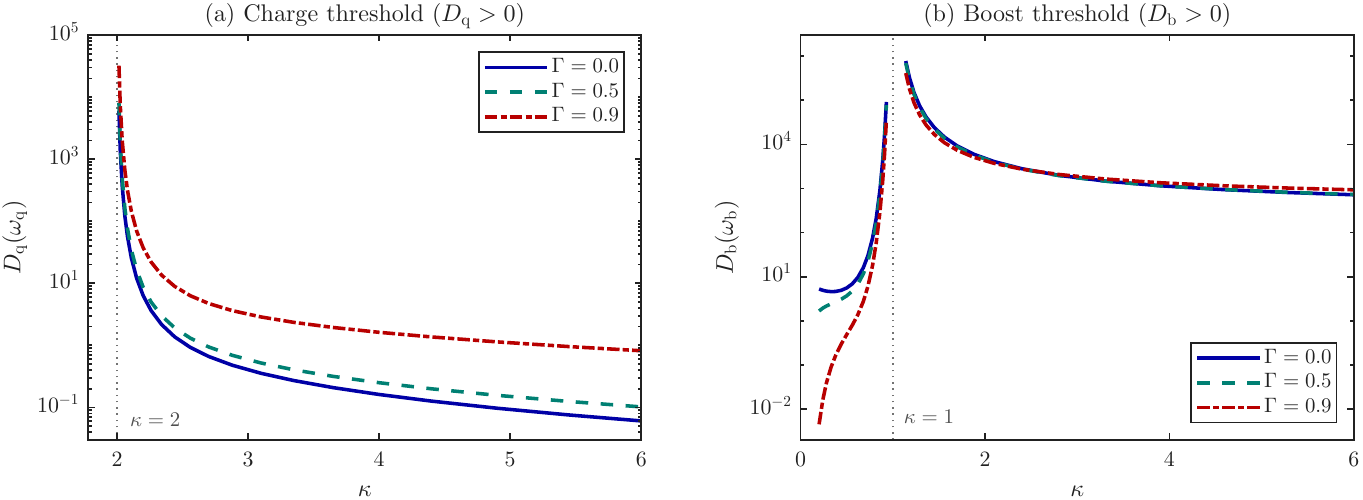}
  \caption{Bifurcation coefficients of Theorem~\ref{thm:splitting-laws} as functions of $\kappa$ for $\Gamma=0.0$, $0.5$, and $0.9$. (a) $D_{\mathrm{q}}(\omega_{\mathrm{q}})>0$ for $\kappa>2$, with a vertical asymptote at $\kappa=2$. (b) $D_{\mathrm{b}}(\omega_{\mathrm{b}})>0$ for $\kappa\neq 1$, with a vertical asymptote at $\kappa=1$.}
  \label{fig:D-sweeps}
\end{figure}

\begin{figure}[htb]
  \centering
  \includegraphics[width=\textwidth]{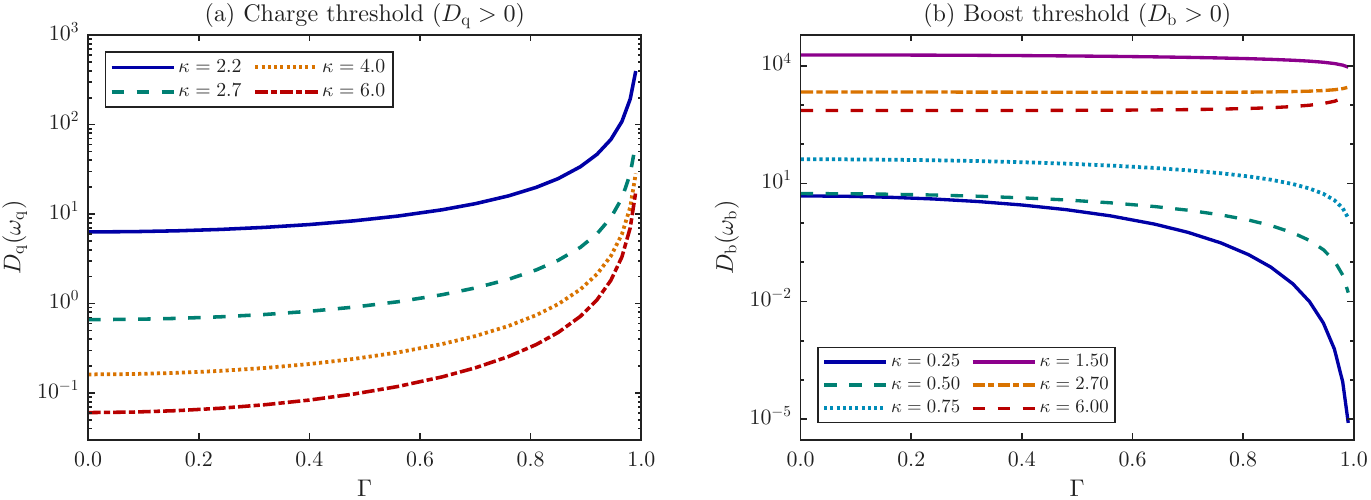}
  \caption{Bifurcation coefficients as functions of $\Gamma\in[0,0.99]$ approaching the $\mathcal{PT}$ limit $\Gamma=1$. (a) $D_{\mathrm{q}}(\omega_{\mathrm{q}})>0$ for representative exponents $\kappa>2$. (b) $D_{\mathrm{b}}(\omega_{\mathrm{b}})>0$ for representative exponents on both sides of $\kappa=1$.}
  \label{fig:D-gamma-sweeps}
\end{figure}

We first determine the signs of $D_{\mathrm{q}}(\omega_{\mathrm{q}})$ and $D_{\mathrm{b}}(\omega_{\mathrm{b}})$ by solving the Jordan-chain systems~\eqref{eq:L-jordan-chain} across the $(\kappa,\Gamma)$ plane. Figures~\ref{fig:D-sweeps} and~\ref{fig:D-gamma-sweeps} show their dependence on the nonlinearity exponent $\kappa$ and on the gain-loss strength $\Gamma$.

At every sampled point, $D_{\mathrm{q}}(\omega_{\mathrm{q}})>0$ for $\kappa>2$ and $D_{\mathrm{b}}(\omega_{\mathrm{b}})>0$ for $\kappa\neq 1$. Each coefficient diverges where its threshold reaches an edge of the gap. In Fig.~\ref{fig:D-sweeps}(a), $D_{\mathrm{q}}(\omega_{\mathrm{q}})$ diverges as $\kappa\to 2^+$, where $\nu_{\mathrm{q}}(\kappa)$ reaches the upper edge $\nu=1$, and it decreases smoothly at larger $\kappa$. In Fig.~\ref{fig:D-sweeps}(b), $D_{\mathrm{b}}(\omega_{\mathrm{b}})$ diverges on both sides of the integrable exponent $\kappa=1$, where $\nu_{\mathrm{b}}(\kappa)$ reaches the lower edge $\nu=-1$.

Since $\mathcal{Q}''(\omega_{\mathrm{q}})>0$ and $\mathcal{I}_{\mathrm{b}}'(\omega_{\mathrm{b}})>0$ by Theorem~\ref{thm:splitting-laws}, these positive signs confirm the sign rule of Remark~\ref{rem:sign-rule-conservative} for all the parameters studied. When the frequency leaves the generalized-VK-stable window~\eqref{eq:vk-boost-window}, above $\nu_{\mathrm{q}}$ for $\kappa>2$ or below $\nu_{\mathrm{b}}$ for $\kappa\neq 1$, a real pair $\pm\lambda$ emerges from the origin with $|\lambda|\propto|\omega-\omega_{\mathrm{q,b}}|^{1/2}$, and the soliton becomes unstable. Just inside the window, this pair is purely imaginary. At $\Gamma=0$, this agrees with the conservative thresholds and boost-threshold scaling of Ref.~\cite{JacobsKhareCooper2026}, and our results extend them to all $\Gamma\in[0,1)$.

\subsection{Oscillatory instabilities and stabilization}
\label{subsec:stability-diagrams}

The results above describe the instabilities that start at $\lambda=0$. They affect only the solitons outside the window $\nu_{\mathrm{b}}(\kappa)<\nu<\nu_{\mathrm{q}}(\kappa)$ of Eq.~\eqref{eq:vk-boost-window}. It remains to see whether the solitons inside the window are stable. To answer this, we examine the full spectrum of $\mathcal{L}$ with the two-stage method of Subsection~\ref{subsec:L-discretization}, for twelve exponents between $\kappa=0.25$ and $\kappa=4$ that cover every regime with $\kappa>0$ of Table~\ref{tab:classification}.

Inside the window, we find no real eigenvalue other than $\lambda=0$ at any of these exponents. The only instabilities are oscillatory, produced by complex quartets $\{\pm\lambda,\pm\lambda^*\}$ with $\mathrm{Re}\,\lambda>0$ and $\mathrm{Im}\,\lambda\neq 0$, which are typical of non-integrable Dirac models~\cite{BarashenkovPelinovskyZemlyanaya1998,BarashenkovZemlyanaya2000,BoussaidComech2019,JacobsKhareCooper2026}. At the integrable exponent $\kappa=1$ there are no quartets and all the solitons are stable, as expected from the gauge equivalence between the cubic $\mathcal{PT}$-symmetric model and the integrable massive Thirring model~\cite{AlexeevaBarashenkovSaxena2019}.

For $\kappa\neq 1$, the quartets appear in the lower part of the window. The frequencies of the unstable solitons form a band that starts at the threshold $\nu_{\mathrm{b}}(\kappa)$, which we call the main band. At some exponents there are also weaker secondary bands at higher frequencies, separated from the main band by stable solitons.

\begin{figure}[htbp]
  \centering
  \includegraphics[width=\textwidth]{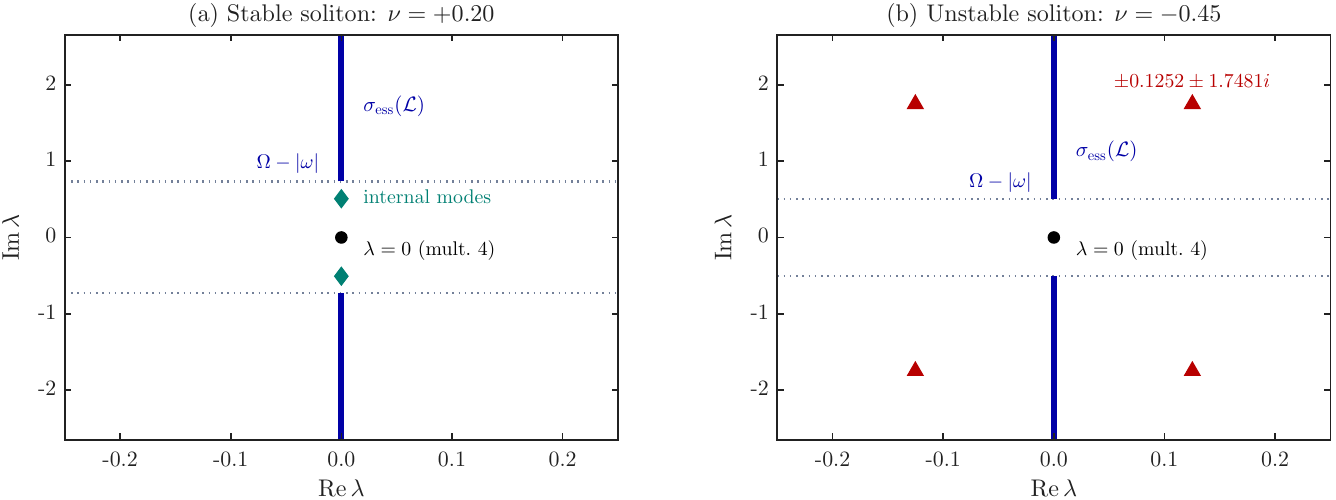}
  \caption{Spectra of $\mathcal{L}$ at $\kappa=2.7$ and $\Gamma=0.4$, for which $\nu_{\mathrm{q}}(2.7)\approx 0.364$ and $\nu_{\mathrm{b}}(2.7)\approx -0.981$, so that both frequencies lie inside the window~\eqref{eq:vk-boost-window}. Thick blue bars denote the essential spectrum $|\mathrm{Im}\,\lambda|\ge\Omega-|\omega|$, dotted lines mark $\pm i(\Omega-|\omega|)$, and the black dot marks $\lambda=0$ (multiplicity $4$). (a) Stable soliton at $\nu=+0.20$, with purely imaginary internal modes (teal diamonds). (b) Unstable soliton at $\nu=-0.45$, with an oscillatory quartet (red triangles).}
  \label{fig:spectrum-plane}
\end{figure}

Figure~\ref{fig:spectrum-plane} compares a soliton outside the unstable bands with one inside the main band, for $\kappa=2.7$ and $\Gamma=0.4$. The first one, with $\nu=0.20$, is stable, because its whole spectrum lies on the imaginary axis. The second one, with $\nu=-0.45$, has a quartet outside this axis, so a small perturbation oscillates and grows exponentially.

\begin{figure}[htbp]
  \centering
  \includegraphics[width=\textwidth]{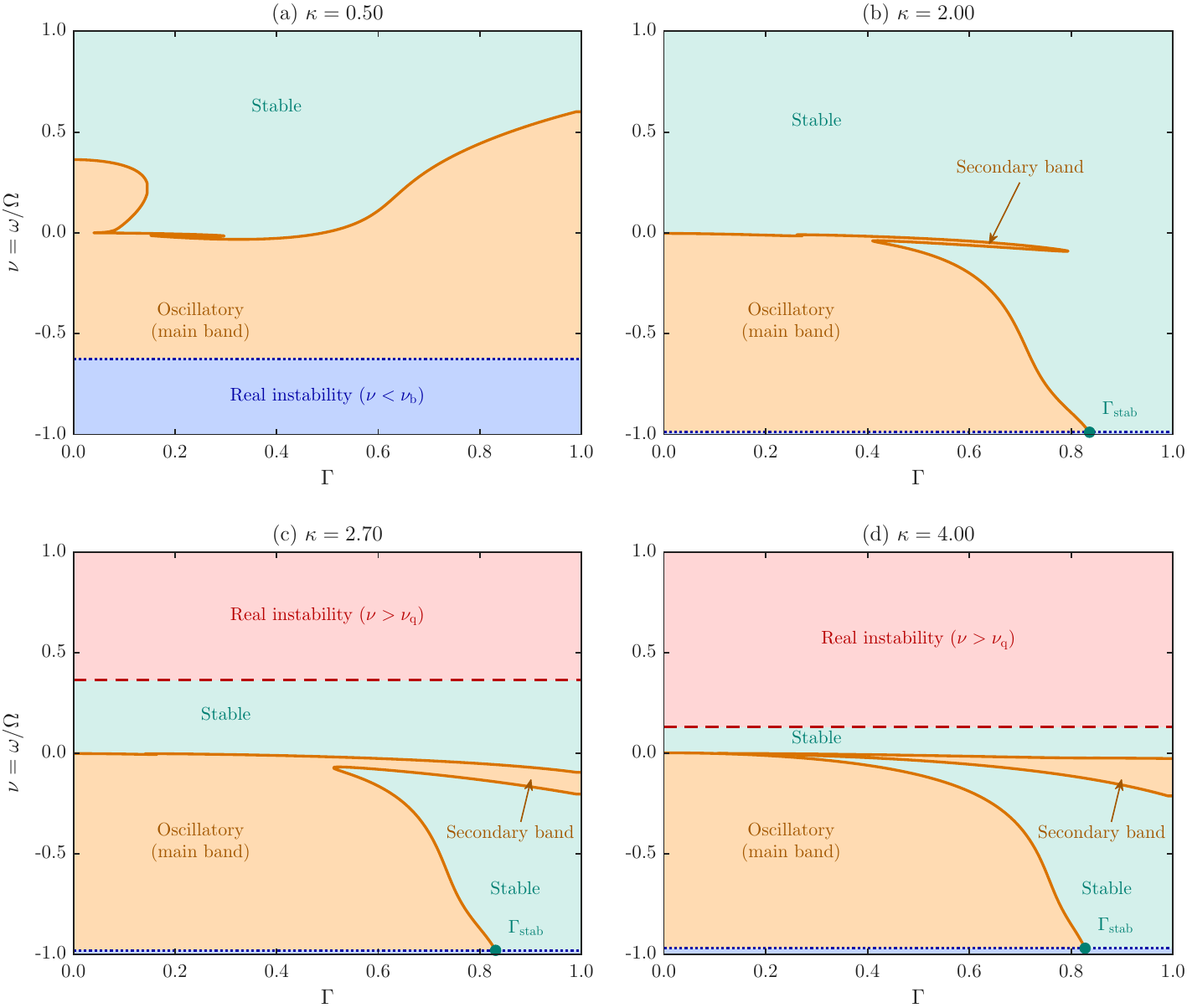}
  \caption{Stability phase diagrams in the $(\Gamma,\nu)$-plane for (a) $\kappa=0.50$, (b) $\kappa=2.00$, (c) $\kappa=2.70$, and (d) $\kappa=4.00$. Horizontal dashed red lines mark $\nu_{\mathrm{q}}(\kappa)$ and dotted blue lines mark $\nu_{\mathrm{b}}(\kappa)$, bounding the pale red and blue regions of real generalized-VK instability. Orange regions are oscillatorily unstable ($\mathrm{Re}\,\lambda>5\times 10^{-5}\,\Omega$), bounded by solid orange curves that mark the edges of the main and secondary bands, while pale teal regions are spectrally stable. Teal dots mark $\Gamma_{\mathrm{stab}}(\kappa)$, where the main band closes at $\nu_{\mathrm{b}}$. In (c) and (d), a weaker secondary band survives above $\Gamma_{\mathrm{stab}}(\kappa)$.}
  \label{fig:stability-regions}
\end{figure}

\begin{figure}[htbp]
  \centering
  \includegraphics[width=\textwidth]{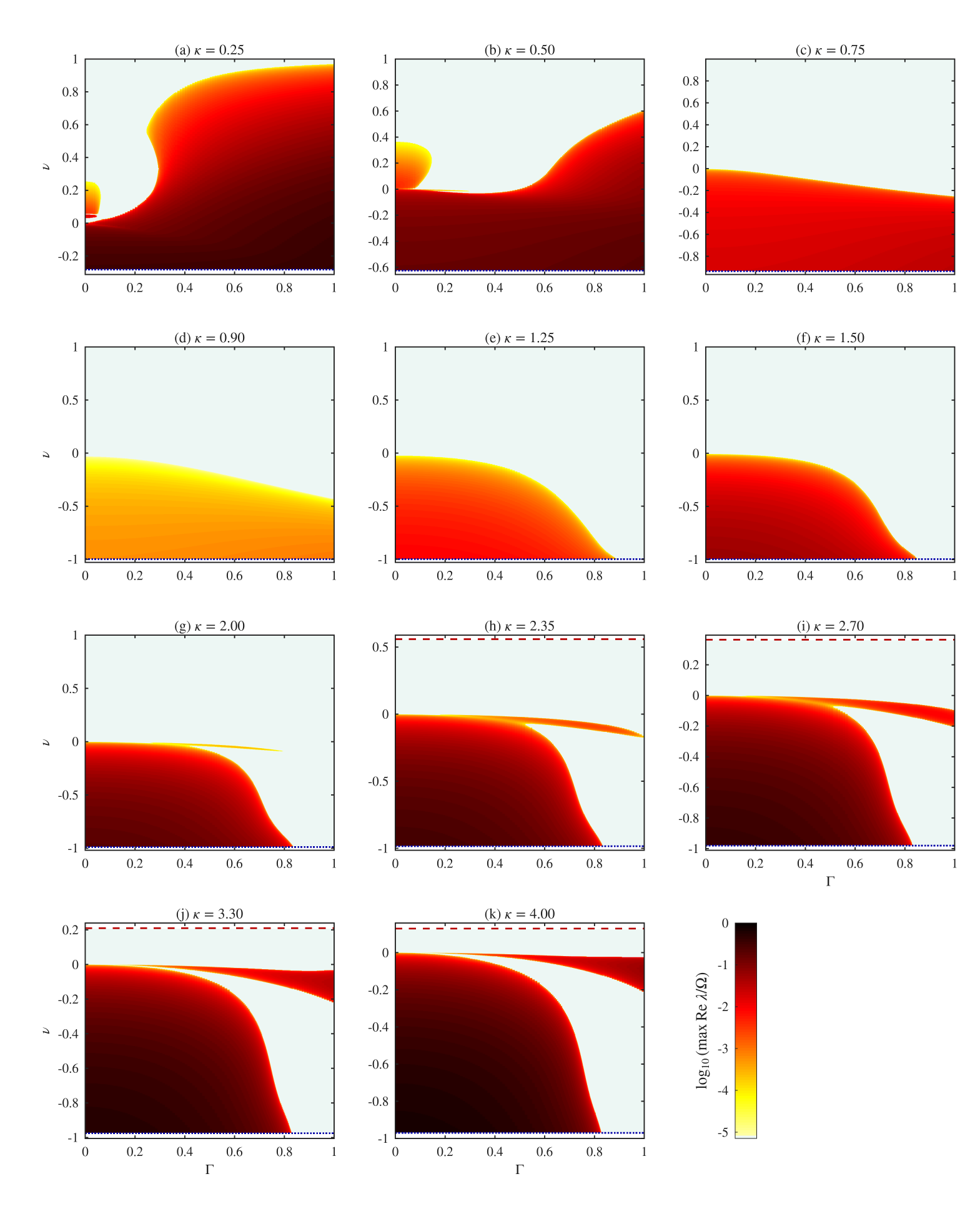}
  \caption{Largest oscillatory growth rate, $\log_{10}(\max\mathrm{Re}\,\lambda/\Omega)$, across the $(\Gamma,\nu)$ window for the eleven sampled non-integrable exponents: $\kappa<1$ (a)--(d), $1<\kappa<2$ (e,f), and $\kappa\ge 2$ (g)--(k). All panels share the same color scale. Dotted blue lines mark $\nu_{\mathrm{b}}(\kappa)$ and dashed red lines mark $\nu_{\mathrm{q}}(\kappa)$, which exists only for $\kappa>2$. Pale teal areas are spectrally stable ($\mathrm{Re}\,\lambda\le 5\times 10^{-5}\,\Omega$). In (d), where the instability is much weaker, this detection threshold is lowered to $10^{-5}\,\Omega$. Darker colors mean faster growth.}
  \label{fig:growth-maps}
\end{figure}

We now study how the unstable bands change with gain and loss. Figure~\ref{fig:stability-regions} shows the stable and unstable regions of the $(\Gamma,\nu)$ plane for four exponents, and Fig.~\ref{fig:growth-maps} shows the growth rate of the oscillatory instability for the eleven exponents with $\kappa\neq 1$. The limits of the window, $\nu_{\mathrm{b}}$ and $\nu_{\mathrm{q}}$, do not depend on $\Gamma$ because of the scaling law~\eqref{eq:scaling-law}. Only the oscillatory bands change, and they do so differently for $\kappa<1$ and for $\kappa>1$.

For $\kappa<1$, the main band is present at every value of $\Gamma$ studied. At $\kappa=0.25$ and $\kappa=0.50$, strong gain and loss make it wider. At $\Gamma=0.99$ the band reaches $\nu\approx 0.60$ for $\kappa=0.50$ and $\nu\approx 0.97$ for $\kappa=0.25$, where almost no stable solitons remain. At $\kappa=0.75$ and $\kappa=0.90$, which are closer to the integrable case, gain and loss make the band narrower. The secondary bands visible for $\Gamma\lesssim 0.3$ in Figs.~\ref{fig:stability-regions}(a) and~\ref{fig:growth-maps}(a,b) are much weaker than the main band, and they either disappear or merge with it as $\Gamma$ increases.

For $\kappa>1$, gain and loss weaken the main band and can remove it completely. As $\Gamma$ increases, its growth rate decreases and its upper edge moves down toward $\nu_{\mathrm{b}}$, where the band starts. The band closes when both edges meet, at a value of $\Gamma$ that we denote $\Gamma_{\mathrm{stab}}(\kappa)$. These closing points are marked with teal dots in Fig.~\ref{fig:stability-regions}(b)--(d).

\begin{figure}[htbp]
  \centering
  \includegraphics[width=0.78\textwidth]{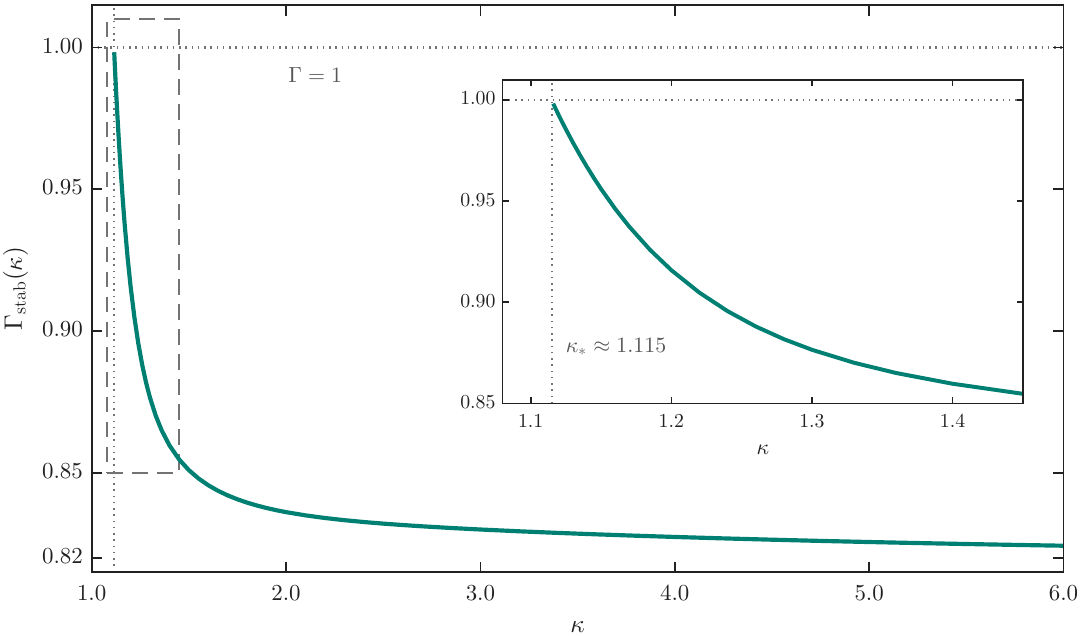}
  \caption{Value $\Gamma_{\mathrm{stab}}(\kappa)$ at which the main band closes, as a function of the exponent $\kappa$. The main band exists below the curve and disappears above it. The curve reaches the $\mathcal{PT}$-breaking boundary $\Gamma=1$ at $\kappa_*\approx 1.115$. Above $\kappa\approx 2$, a weaker secondary band can still be present above the curve. The inset enlarges the region inside the dashed box.}
  \label{fig:gamma-stab}
\end{figure}

The amount of gain and loss needed to close the main band depends on how far $\kappa$ is from the integrable case, as Fig.~\ref{fig:gamma-stab} shows. For $\kappa\ge 1.5$ it hardly changes, and $\Gamma_{\mathrm{stab}}$ stays close to $0.83$. As $\kappa$ approaches $1$, however, closing the band requires more and more gain and loss, until $\Gamma_{\mathrm{stab}}$ reaches the $\mathcal{PT}$-breaking boundary $\Gamma=1$ at $\kappa_*\approx 1.115$. Below this exponent the main band remains open up to $\Gamma=1$.

The change from $\kappa<1$ to $\kappa>1$ is gradual. At $\Gamma=0$ the main band covers almost all the negative frequencies of the window for every exponent, and what changes with $\kappa$ is how its upper edge moves as gain and loss increase. The frequency that this edge reaches as $\Gamma\to 1$ decreases with $\kappa$ (Fig.~\ref{fig:growth-maps}(a)--(d)), and additional exponents between $0.95$ and $1.15$ show that it does so continuously across $\kappa=1$, until it coincides with $\nu_{\mathrm{b}}$ at $\kappa_*$. For larger exponents the edge reaches $\nu_{\mathrm{b}}$ before $\Gamma=1$, at $\Gamma_{\mathrm{stab}}(\kappa)$. What distinguishes the integrable case is the strength of the instability. As $\kappa$ approaches $1$ from either side, the band does not become narrower until it disappears. Instead, its growth rate decreases to zero, and at $\kappa=1$ all the solitons are spectrally stable.

Closing the main band does not always stabilize the whole window, because a secondary band may remain. Among the exponents with $\kappa>1$, a secondary band appears from $\kappa=2$ onward, just below $\nu=0$, and we never find more than one at the same $\Gamma$. This band forms in two ways: at $\kappa=2.00$, $2.35$, and $2.70$, a stable gap opens inside the main band as $\Gamma$ increases, and the part above the gap becomes the secondary band (Fig.~\ref{fig:stability-regions}(b,c)), whereas at $\kappa=3.30$ and $\kappa=4.00$ it appears separately, above the main one (Fig.~\ref{fig:stability-regions}(d)). In both cases the instability is weaker than that of the main band at $\Gamma=0$, but it becomes stronger as $\kappa$ increases (Fig.~\ref{fig:growth-maps}(g)--(k)). Inside the window, all the unstable frequencies that we find for $\kappa>1$ are negative, so the solitons with $0<\nu<\nu_{\mathrm{q}}$ are spectrally stable at every $\Gamma$ studied.

The main result of this section is that gain and loss can stabilize solitons. This is not what one might expect, since gain and loss are often a source of instability. In the $\mathcal{PT}$-symmetric Gross--Neveu model, for example, they shrink the stability domain~\cite{CarrenoNavas2026}. Here, for every $\kappa>\kappa_*$ studied, they remove the main band, which contains the strongest oscillatory instability of the conservative model, once $\Gamma$ exceeds $\Gamma_{\mathrm{stab}}(\kappa)$. Many solitons that are unstable at $\Gamma=0$ therefore become stable. Additional exponents between $2$ and $2.35$ show that the stabilization is complete for $\kappa_*<\kappa\lesssim 2.3$, because at sufficiently large $\Gamma$ we detect no instability in the whole window, which up to $\kappa=2$ is practically the whole gap. For larger exponents the secondary band persists up to the largest $\Gamma$ studied, but its instability is much weaker than the one that has been removed.

This stabilization requires a nonlinearity stronger than cubic, because for $\kappa<1$ gain and loss increase the largest growth rate relative to the gap instead of decreasing it (Fig.~\ref{fig:growth-maps}(a)--(d)). The exponent of the nonlinearity therefore determines whether gain and loss act in favor of stability or against it.

%%--------------------------------------------------------------------
\section{Conclusions}
\label{sec:conclusions}
%%--------------------------------------------------------------------

We have studied the existence and spectral stability of solitons in a massive Thirring model with arbitrary nonlinearity exponent $\kappa>0$ and $\mathcal{PT}$-symmetric gain and loss of strength $\Gamma$. The main result is that gain and loss can stabilize solitons that are unstable in the conservative model. In that model all the solitons are stable at the integrable exponent $\kappa=1$, whereas at every exponent $\kappa>1$ studied almost all those with negative frequency are unstable, because quartets of complex eigenvalues form a main band of unstable frequencies. When $\kappa>\kappa_*\approx 1.115$, this band disappears once $\Gamma$ exceeds a value $\Gamma_{\mathrm{stab}}(\kappa)$, and up to $\kappa\approx 2$ practically the whole soliton family is then spectrally stable. At larger exponents, a much weaker oscillatory instability can remain in a narrow band just below $\omega=0$.

This stabilization depends on the nonlinearity and not only on the strength of the gain and loss. For $\kappa<1$ the main band is present at every $\Gamma$ studied, and gain and loss increase its largest growth rate relative to the gap. They also act against stability in the $\mathcal{PT}$-symmetric Gross--Neveu model~\cite{CarrenoNavas2026}, which has the same linear part but a scalar interaction.

Our main analytical result is a generalized Vakhitov--Kolokolov criterion for the other instability of the solitons, which is due to real eigenvalues that emerge from $\lambda=0$. The thresholds of this instability are the solutions of
\[
  \mathcal{Q}'(\omega)\,\mathcal{I}_{\mathrm{b}}(\omega)=0.
\]
The first factor is the slope of the charge, as in the classical criterion, and vanishes only for $\kappa>2$, at a positive frequency. The second is the boost integral~\eqref{eq:Ib-formula}, which comes from Lorentz covariance and vanishes for every $\kappa\neq 1$, at a negative frequency. This second condition replaces the zero-energy condition of conservative Dirac models~\cite{BerkolaikoComechSukhtayev2015}, which is no longer valid when $\Gamma\neq 0$. The linearized operator is not self-adjoint when $\Gamma\neq 0$, but the criterion can still be obtained explicitly for every $\kappa$ and $\Gamma$. The conservation of a weighted charge gives the solitons in closed form, and a weighted intertwining identity gives the kernel of the adjoint operator. Since both thresholds are proportional to the half-width $\Omega=\sqrt{1-\Gamma^2}$ of the spectral gap, gain and loss do not change their position relative to it, and they modify the stability region only through the quartets.

The stabilization has been found numerically and still lacks an analytical explanation, which requires proving the existence of the quartets for $\kappa\neq 1$ and determining how they depend on $\kappa$ and $\Gamma$, in particular the value $\Gamma_{\mathrm{stab}}(\kappa)$ at which the main band disappears. It also remains to prove that the two coefficients of the Lyapunov--Schmidt reduction are positive, as we find at every point studied, which would confirm that a real unstable eigenvalue always appears beyond each threshold.

%%--------------------------------------------------------------------
\section*{Acknowledgments}
%%--------------------------------------------------------------------

The author thanks Niurka R. Quintero for valuable discussions, for a careful reading of the manuscript, and for suggestions that simplified several proofs. The author also thanks IMUS for access to its cluster, on which the stability diagrams were calculated. This work was supported by Grant FPU24/00951 from the Ministerio de Ciencia, Innovaci\'{o}n y Universidades (Spain).

\paragraph{Data availability statement} The data and codes used to generate the numerical results of this paper are available from the author upon request.

%%--------------------------------------------------------------------
\appendix
\section{Symmetries and Conservation Laws}
\label{app:conservation}
%%--------------------------------------------------------------------

This appendix proves the symmetries, the charge conservation law, and the energy--momentum balance laws of Section~\ref{sec:model}.

\begin{proof}[Proof of Proposition~\ref{prop:symmetries}]
\emph{Part~(i).} A global phase rotation multiplies every term of Eq.~\eqref{eq:model-covariant} by the same phase factor, and no coefficient of this equation depends on $(t,x)$. Hence phase rotations and spacetime translations map solutions onto solutions.

\emph{Part~(ii).} The Dirac matrices are real, and $\gamma^0$ anticommutes with $\gamma^1$ and $\gamma^5$. Hence, if $\psi$ solves Eq.~\eqref{eq:model-covariant}, then $\mathcal{P}\psi$ and $\mathcal{T}\psi$ solve the same equation with $-\Gamma$ instead of $\Gamma$. Applying the transformation $\mathcal{PT}$ defined by Eq.~\eqref{eq:PT-action} to Eq.~\eqref{eq:model-covariant}, we obtain the complex conjugate of this equation evaluated at $(-t,-x)$, which is satisfied. Therefore $\mathcal{PT}\psi$ is also a solution of Eq.~\eqref{eq:model-covariant}.

\emph{Part~(iii).} The operator $\mathcal{R}_\chi$ multiplies $u$ by $e^{\chi/2}$ and $v$ by $e^{-\chi/2}$, so $|u||v|$ does not change. The chain rule gives $\partial_t\mp\partial_x=e^{\mp\chi}(\partial_{\tilde t}\mp\partial_{\tilde x})$. All the terms of Eq.~\eqref{eq:eom-u} are therefore multiplied by $e^{-\chi/2}$, and all the terms of Eq.~\eqref{eq:eom-v} by $e^{\chi/2}$. Hence $\mathcal{R}_\chi\psi$ is a solution.
\end{proof}

\begin{proof}[Proof of Proposition~\ref{prop:charge-conservation}]
Multiplying Eq.~\eqref{eq:model-covariant} on the left by $\bar\psi$ and its adjoint equation on the right by $\psi$, and subtracting the resulting equations, we obtain
\[
  i\partial_\mu(\bar\psi\gamma^\mu\psi)=2\Gamma\,\bar\psi\gamma^5\psi,
\]
so the ordinary current is not conserved when $\Gamma\neq 0$. Multiplying now Eq.~\eqref{eq:model-covariant} on the left by $\bar\psi\gamma^5$ and its adjoint equation on the right by $\gamma^5\psi$, and adding the resulting equations, we get
\[
  i\partial_\mu(\bar\psi\gamma^\mu\gamma^5\psi)=2\,\bar\psi\gamma^5\psi.
\]
With the definition~\eqref{eq:jmu-def}, the continuity equation~\eqref{eq:charge-continuity} follows from these two equations. Integrating it over $\mathbb{R}$, we conclude that the charge~\eqref{eq:total-charge-def} of a localized solution is conserved.
\end{proof}

\begin{proof}[Proof of Proposition~\ref{prop:energy-momentum-balance}]
We multiply Eq.~\eqref{eq:eom-u} by $u_x^*$ and Eq.~\eqref{eq:eom-v} by $v_x^*$, add to each equation its complex conjugate (c.c.), and add the two resulting equations. The terms with $|u_x|^2$ and $|v_x|^2$ cancel, and grouping the mass and nonlinear terms into spatial derivatives gives
\begin{align*}
  &-i(u_x^*u_t+v_x^*v_t-\mathrm{c.c.})
  -\partial_x\!\left(uv^*+u^*v+\frac{2}{\kappa+1}|u|^{\kappa+1}|v|^{\kappa+1}\right)\\
  &\qquad=\Gamma(uv_x^*+u^*v_x-vu_x^*-v^*u_x).
\end{align*}
Using the identity
\begin{align*}
  -i(u_x^*u_t+v_x^*v_t-\mathrm{c.c.})
  &=\frac{i}{2}\partial_t(u_x u^*-u_x^* u+v_x v^*-v_x^* v)\\
  &\quad+\frac{i}{2}\partial_x(u_t^* u-u_t u^*+v_t^* v-v_t v^*)
\end{align*}
together with $\mathcal{P}_\kappa$ and $\Theta_\kappa$ in Eq.~\eqref{eq:raw-HP-densities}, we obtain
\[
  \partial_t\bigl[\mathcal{P}_\kappa-\Gamma(uv^*+u^*v)\bigr]+\partial_x\Theta_\kappa
  =\Gamma(uv_x^*+u^*v_x-vu_x^*-v^*u_x).
\]
Now we multiply Eq.~\eqref{eq:eom-u} by $v^*$ and Eq.~\eqref{eq:eom-v} by $u^*$, and subtract from each equation its complex conjugate. Adding the two resulting equations, we obtain the identity
\[
  uv_x^*+u^*v_x-vu_x^*-v^*u_x
  =-\partial_t(uv^*+u^*v)+i(uv^*-u^*v)\,S[\psi]^{\frac{\kappa-1}{2}}J^1[\psi].
\]
Inserting it into the previous equation gives the momentum balance~\eqref{eq:momentum-balance-kappa}.

The energy balance~\eqref{eq:energy-balance-kappa} is obtained in a similar way. We multiply Eqs.~\eqref{eq:eom-u} and~\eqref{eq:eom-v} by $u_t^*$ and $v_t^*$, respectively, instead of $u_x^*$ and $v_x^*$, and in the second part we subtract the two resulting equations instead of adding them.
\end{proof}

%%--------------------------------------------------------------------
\section{Construction of the Stationary Solitons}
\label{app:solitons}
%%--------------------------------------------------------------------

This appendix proves Theorem~\ref{thm:soliton}. The charge law reduces the stationary equations to a system of three equations. This system has a first integral, and with it the equations can be solved explicitly. A final remark treats the exponents $\kappa\le 0$.

\begin{proof}[Proof of Theorem~\ref{thm:soliton}]
The charge density of a stationary solution does not depend on time, so by Proposition~\ref{prop:charge-conservation} the charge flux
\[
  j^1=(1-\Gamma)b^2-(1+\Gamma)a^2
\]
is constant in $x$. The constant is zero because $a,b\to 0$ as $|x|\to\infty$. Since $a,b\ge 0$, this gives the amplitude balance~\eqref{eq:alpha-constraint} on $\mathbb{R}$. With
\[
  (1+\Gamma)\alpha=(1-\Gamma)\alpha^{-1}=\Omega,
\]
inserting $a=\alpha b$ into Eq.~\eqref{eq:bx-stat} gives
\begin{equation}
  b_x=\Omega\,b\sin\eta
  \label{eq:bx-red}
\end{equation}
on $\mathbb{R}$, whose solution is
\[
  b(x)=b(0)\exp\!\left(\Omega\int_0^x\sin\eta(y)\,dy\right).
\]
If $b(0)=0$, then $b$ and $a=\alpha b$ vanish everywhere, which contradicts $(a,b)\not\equiv(0,0)$. Hence $b(0)>0$, and therefore $a(x),b(x)>0$ for every $x\in\mathbb{R}$. Equations~\eqref{eq:thetax-stat}--\eqref{eq:phix-stat} then hold on $\mathbb{R}$ as well, and inserting $a=\alpha b$ into them gives
\begin{align}
  \eta_x&=2\omega+2\Omega\cos\eta+C_\kappa b^{2\kappa},
  \label{eq:etax-red}\\
  \beta_x&=-\Gamma C_\kappa b^{2\kappa},
  \label{eq:betax-red}
\end{align}
with the constant
\begin{equation}
  C_\kappa:=\frac{2}{1+\Gamma}\,\alpha^{\kappa-1}>0.
  \label{eq:Ckappa-def}
\end{equation}

The system~\eqref{eq:bx-red}--\eqref{eq:betax-red} has a first integral. By Eqs.~\eqref{eq:bx-red} and~\eqref{eq:etax-red},
\begin{equation}
  \frac{d}{dx}\left[\omega b^2+\Omega b^2\cos\eta+\frac{C_\kappa}{2(\kappa+1)}b^{2\kappa+2}\right]
  =b\,b_x\,\eta_x-\Omega\,b^2\sin\eta\,\eta_x=0.
  \label{eq:conserved-bracket}
\end{equation}
The bracket is therefore constant, and it must vanish because $b\to 0$ as $|x|\to\infty$. Dividing by $b^2>0$, we obtain
\begin{equation}
  C_\kappa b^{2\kappa}=-2(\kappa+1)(\omega+\Omega\cos\eta).
  \label{eq:first-integral}
\end{equation}
The left-hand side is positive and tends to zero as $|x|\to\infty$, so $\omega+\Omega\cos\eta$ is negative and tends to zero. This is possible only if $-\Omega\le\omega<\Omega$. At the lower edge $\omega=-\Omega$, integration gives, up to a translation, the algebraic profile
\begin{equation}
  b(x)=\left[\frac{2(\kappa+1)(1+\Gamma)\alpha^{1-\kappa}\Omega}{1+4\kappa^2\Omega^2x^2}\right]^{\frac{1}{2\kappa}},
  \label{eq:algebraic-profile}
\end{equation}
which decays as $|x|^{-1/\kappa}$. It is square integrable for $\kappa<2$, and at $\kappa=1$ it corresponds to the algebraic soliton of the cubic massive Thirring model~\cite{HanHePelinovsky2024}. An exponentially localized soliton therefore needs $|\omega|<\Omega$, which is Eq.~\eqref{eq:existence-conditions}.

We now solve the system for $|\omega|<\Omega$. Substituting Eq.~\eqref{eq:first-integral} into Eq.~\eqref{eq:etax-red} gives an equation for $\eta$ alone,
\begin{equation}
  \eta_x=-2\kappa(\omega+\Omega\cos\eta)=\frac{\kappa}{\kappa+1}C_\kappa b^{2\kappa}>0.
  \label{eq:eta-closed}
\end{equation}
The solution is, up to a translation,
\[
  \tan\frac{\eta(x)}{2}=-s_*\coth(\kappa\varepsilon x),
  \qquad x\neq 0,
  \qquad
  s_*=\sqrt{\frac{\Omega+\omega}{\Omega-\omega}}.
\]
The pole at $x=0$ corresponds to $\eta(0)=\pi$. The phase $\eta$ is smooth and increasing through this point, and it is given by Eq.~\eqref{eq:eta-beta-explicit} with $x_0=0$.

The amplitude follows from Eq.~\eqref{eq:first-integral}. Expressing $\cos\eta$ in terms of $\tan(\eta/2)$, we find
\[
  \omega+\Omega\cos\eta=-\frac{\varepsilon^2}{\omega+\Omega\cosh(2\kappa\varepsilon x)},
\]
and hence $b$ and $a=\alpha b$ in Eq.~\eqref{eq:b-explicit}. For the phase sum, Eqs.~\eqref{eq:betax-red} and~\eqref{eq:eta-closed} give
\[
  \beta_x=-\frac{\kappa+1}{\kappa}\,\Gamma\,\eta_x.
\]
Integration with $\beta(0)=\beta_0$ gives $\beta$ in Eq.~\eqref{eq:eta-beta-explicit}, and the individual phases $\theta=(\beta-\eta)/2$ and $\varphi=(\beta+\eta)/2$ are those of Eqs.~\eqref{eq:theta-explicit}--\eqref{eq:phi-explicit}.

The functions $a,b,\theta,\varphi$ are smooth because the denominator in Eq.~\eqref{eq:b-explicit} is positive, and $b$ decays as $e^{-\varepsilon|x|}$ as $|x|\to\infty$.
\end{proof}

\begin{remark}[Exponents $\kappa\le 0$]
Equations~\eqref{eq:bx-red}--\eqref{eq:betax-red} also make sense for $\kappa\le 0$, but then they have no nontrivial localized solutions.
\end{remark}

%%--------------------------------------------------------------------
\section{Essential Spectrum and Kernel Dimension}
\label{app:essential}
%%--------------------------------------------------------------------

This appendix proves Theorem~\ref{thm:completeness}. Far from the soliton the linearized operator has constant coefficients, and a Fourier transform gives its essential spectrum. The dimension of the kernel then follows from counting the solutions of $\mathcal{L}\Phi=0$ that decay at infinity.

\begin{proof}[Proof of Theorem~\ref{thm:completeness}]
We put the phases of the soliton back into the perturbation~\eqref{eq:perturbation-ansatz} and use the variables
\[
  w:=e^{i\theta}(p_1+iq_1),
  \qquad
  z:=e^{i\varphi}(p_2+iq_2).
\]
This change of variables and its inverse are bounded, because $\theta_x$ and $\varphi_x$ are bounded. In the new variables, $\mathcal{L}$ is the sum of the constant-coefficient operator
\[
  \mathcal{L}_\infty\begin{pmatrix}w\\z\end{pmatrix}
  =\begin{pmatrix}w_x+i\omega w+i(1-\Gamma)z\\
  -z_x+i\omega z+i(1+\Gamma)w\end{pmatrix}
\]
and of terms proportional to $\mathcal{N}(x)$, which decay as $O(e^{-2\kappa\varepsilon|x|})$.

On plane waves $e^{ikx}$ with $k\in\mathbb{R}$, the operator $\mathcal{L}_\infty$ acts as a $2\times 2$ matrix whose eigenvalues are
\[
  i\bigl(\omega\pm\sqrt{k^2+\Omega^2}\bigr).
\]
Since $\mathcal{L}$ acts on real functions, the complex conjugates of these values also belong to the spectrum of $\mathcal{L}_\infty$. As $k$ runs over $\mathbb{R}$, the four families of values together fill the two half-lines of Theorem~\ref{thm:completeness}.

If $\lambda$ lies on the half-lines, the Fourier transform of $\mathcal{L}_\infty-\lambda$ is singular for some $k\in\mathbb{R}$, and therefore $\mathcal{L}_\infty-\lambda$ is not Fredholm. If $\lambda$ lies off them, this transform is invertible for every $k$, with an inverse bounded by $C(1+|k|)^{-1}$, and by Plancherel's theorem $\mathcal{L}_\infty-\lambda$ is an isomorphism from $H^1$ onto $L^2$. Since $\mathcal{N}$ decays at infinity, the terms proportional to $\mathcal{N}$ are a compact perturbation, which preserves the Fredholm property and the index~\cite{Kato1995}. Hence $\mathcal{L}-\lambda$ is Fredholm of index zero if and only if $\lambda$ lies off the half-lines. This determines $\sigma_{\mathrm{ess}}(\mathcal{L})$, and the rest of the spectrum consists of isolated eigenvalues of finite algebraic multiplicity.

In particular, for $\lambda=0$ the operators $\mathcal{L}$ and $\mathbb{H}=\mathbb{J}\mathcal{L}$ are Fredholm of index zero, and $\dim\ker\mathbb{H}=\dim\ker\mathbb{H}^\dagger$. It remains to find this dimension. The equation $\mathcal{L}_\infty(w,z)^T=0$ is a linear system with constant coefficients, whose solutions behave as $e^{\varepsilon x}$ and $e^{-\varepsilon x}$. Since each exponent has real multiplicity two and the terms proportional to $\mathcal{N}$ decay exponentially, the solutions of $\mathcal{L}\Phi=0$ that decay as $x\to+\infty$ also form a space of dimension two~\cite{CoddingtonLevinson1955}. Every element of $\ker\mathbb{H}$ belongs to this space, and therefore $\dim\ker\mathbb{H}\le 2$. Since $\Phi_g$ and $\Phi_x$ are linearly independent, they form a basis of $\ker\mathbb{H}$. The kernel of $\mathbb{H}^\dagger$ has the same dimension, and the two modes of Theorem~\ref{thm:adjoint-kernel-explicit} form a basis of it.
\end{proof}

%%--------------------------------------------------------------------
\section{The Solvability Matrix}
\label{app:solvability}
%%--------------------------------------------------------------------

This appendix proves Theorem~\ref{thm:solvability-matrix} by evaluating the four entries of the matrix~\eqref{eq:MVK-def}.

\begin{proof}[Proof of Theorem~\ref{thm:solvability-matrix}]
By Eqs.~\eqref{eq:J-def},~\eqref{eq:jordan-vectors}, and~\eqref{eq:adjoint-kernel-vectors}, the vectors in the inner products are
\begin{align*}
  \mathbb{J}\Phi_\omega&=(-a\theta_\omega,-b\varphi_\omega,a_\omega,b_\omega)^T,
  &
  \mathbb{J}\Phi_{\mathrm{b}}&=\bigl(-\omega xa,-\omega xb,-\tfrac{1}{2}a,\tfrac{1}{2}b\bigr)^T,\\
  \Psi_g^\dagger&=\bigl(0,0,(1+\Gamma)a,(1-\Gamma)b\bigr)^T,
  &
  \Psi_x^\dagger&=\mathbb{G}\Phi_x+\frac{\kappa+1}{\kappa}\frac{\Gamma}{1+\Gamma}\,\mathcal{N}\,\Psi_g^\dagger.
\end{align*}
We also use the amplitude balance~\eqref{eq:alpha-constraint} in the form
\begin{equation}
  (1+\Gamma)a^2=(1-\Gamma)b^2.
  \label{eq:balance-squares}
\end{equation}

\emph{First row.} By Eq.~\eqref{eq:balance-squares} and the definition~\eqref{eq:Q-Bkappa-def} of $\mathcal{Q}$, the first entry is
\[
  \langle\Psi_g^\dagger,\mathbb{J}\Phi_\omega\rangle_{L^2}
  =\int_{\mathbb{R}}\bigl((1+\Gamma)aa_\omega+(1-\Gamma)bb_\omega\bigr)\,dx
  =(1-\Gamma)\,\partial_\omega\int_{\mathbb{R}}b^2\,dx
  =\frac{1}{2}\mathcal{Q}'(\omega).
\]
The second entry is zero, because
\[
  \Psi_g^\dagger\cdot\mathbb{J}\Phi_{\mathrm{b}}=\frac{1}{2}\bigl((1-\Gamma)b^2-(1+\Gamma)a^2\bigr)=0
\]
at every point $x$, due to Eq.~\eqref{eq:balance-squares}.

\emph{Entry $(2,2)$.} Since $\Psi_g^\dagger\cdot\mathbb{J}\Phi_{\mathrm{b}}=0$, we have $\Psi_x^\dagger\cdot\mathbb{J}\Phi_{\mathrm{b}}=\mathbb{G}\Phi_x\cdot\mathbb{J}\Phi_{\mathrm{b}}$. Writing this product out and using Eq.~\eqref{eq:balance-squares} and $\eta=\varphi-\theta$, we obtain
\begin{align*}
  \Psi_x^\dagger\cdot\mathbb{J}\Phi_{\mathrm{b}}
  &=-\omega x\bigl[(1+\Gamma)aa_x+(1-\Gamma)bb_x\bigr]
    +\frac{1}{2}\bigl[(1-\Gamma)b^2\varphi_x-(1+\Gamma)a^2\theta_x\bigr]\\
  &=(1-\Gamma)\Bigl[-\omega x\,\partial_x(b^2)+\frac{1}{2}\,b^2\eta_x\Bigr].
\end{align*}
We integrate the first part by parts,
\[
  -\omega(1-\Gamma)\int_{\mathbb{R}}x\,\partial_x(b^2)\,dx
  =\omega(1-\Gamma)\int_{\mathbb{R}}b^2\,dx
  =\frac{\omega}{2}\mathcal{Q}(\omega),
\]
and for the second part Eqs.~\eqref{eq:Ckappa-def} and~\eqref{eq:eta-closed} give
\[
  \frac{1}{2}(1-\Gamma)\,b^2\eta_x
  =\frac{\kappa}{\kappa+1}\,\alpha^{\kappa+1}b^{2\kappa+2}.
\]
Adding the two integrals, we obtain Eq.~\eqref{eq:Ib-formula}.

\emph{Entry $(2,1)$.} Using the expression for $\Psi_x^\dagger$ above, we split the integral as
\[
  m_{21}(\omega)
  =\int_{\mathbb{R}}\mathbb{G}\Phi_x\cdot\mathbb{J}\Phi_\omega\,dx
    +\frac{\kappa+1}{\kappa}\frac{\Gamma}{1+\Gamma}\int_{\mathbb{R}}\mathcal{N}\,\Psi_g^\dagger\cdot\mathbb{J}\Phi_\omega\,dx.
\]
Writing out the first integrand and using Eq.~\eqref{eq:balance-squares} together with $\beta=\theta+\varphi$ gives
\begin{align*}
  \mathbb{G}\Phi_x\cdot\mathbb{J}\Phi_\omega
  &=(1+\Gamma)(aa_\omega\theta_x-aa_x\theta_\omega)+(1-\Gamma)(bb_\omega\varphi_x-bb_x\varphi_\omega)\\
  &=\frac{1}{2}(1-\Gamma)\bigl[\beta_x\,\partial_\omega(b^2)-\beta_\omega\,\partial_x(b^2)\bigr].
\end{align*}
We integrate the term with $\partial_x(b^2)$ by parts. The boundary terms vanish, because $b$ decays exponentially and $\beta_\omega$ is bounded. Since $\beta_{x\omega}=\beta_{\omega x}$, the two terms combine into a total $\omega$-derivative, and Eq.~\eqref{eq:betax-red} gives
\[
  \int_{\mathbb{R}}\mathbb{G}\Phi_x\cdot\mathbb{J}\Phi_\omega\,dx
  =\frac{1}{2}(1-\Gamma)\,\partial_\omega\int_{\mathbb{R}}b^2\beta_x\,dx
  =-\Gamma\alpha^{\kappa+1}B_\kappa'(\omega).
\]
For the second integral, Eq.~\eqref{eq:balance-squares} gives $\Psi_g^\dagger\cdot\mathbb{J}\Phi_\omega=(1-\Gamma)\,\partial_\omega(b^2)$, and hence
\[
  \frac{\kappa+1}{\kappa}\frac{\Gamma}{1+\Gamma}\int_{\mathbb{R}}\mathcal{N}\,\Psi_g^\dagger\cdot\mathbb{J}\Phi_\omega\,dx
  =\frac{\kappa+1}{\kappa}\,\Gamma\alpha^{\kappa+1}\int_{\mathbb{R}} b^{2\kappa}\,\partial_\omega(b^2)\,dx
  =\frac{1}{\kappa}\,\Gamma\alpha^{\kappa+1}B_\kappa'(\omega).
\]
Adding the two integrals gives
\[
  m_{21}(\omega)=\frac{1-\kappa}{\kappa}\,\Gamma\alpha^{\kappa+1}B_\kappa'(\omega).
\]
The derivative $B_\kappa'$ is given by Eq.~\eqref{eq:Bprime-identity} of Appendix~\ref{app:hypergeometric}, and with it we obtain entry $(2,1)$ of Eq.~\eqref{eq:MVK-explicit}.
\end{proof}

%%--------------------------------------------------------------------
\section{Classification of the Thresholds}
\label{app:hypergeometric}
%%--------------------------------------------------------------------

This appendix proves Theorems~\ref{thm:vk-classification} and~\ref{thm:boost-classification}. With $\nu=\omega/\Omega$, all the functions of $\omega$ are written in terms of the integrals
\begin{equation}
  \Sigma(p,\nu):=\int_0^\infty\frac{dy}{(\nu+\cosh y)^p},
  \qquad
  \partial_\nu\Sigma(p,\nu)=-p\,\Sigma(p+1,\nu),
  \label{eq:Sigma-def}
\end{equation}
which are positive for $p>0$ and $\nu>-1$.

\begin{proposition}
\label{prop:sigma-formulas}
For $\kappa>0$ and $\nu\in(-1,1)$, the soliton charge, its derivative, and the boost integral~\eqref{eq:Ib-formula} are
\begin{align}
  \mathcal{Q}(\omega)&=\frac{2(\kappa+1)^{1/\kappa}}{\kappa}\,\Omega^{\frac{2}{\kappa}}(1-\nu^2)^{\frac{1}{\kappa}-\frac{1}{2}}\,\Sigma\!\left(\frac{1}{\kappa},\nu\right),
  \label{eq:Q-sigma}\\
  \mathcal{Q}'(\omega)&=-\frac{2(\kappa+1)^{1/\kappa}}{\kappa}\,\Omega^{\frac{2}{\kappa}-1}(1-\nu^2)^{\frac{1}{\kappa}-\frac{3}{2}}\,\mathcal{V}_\kappa(\nu),
  \label{eq:Qprime-sigma}\\
  \mathcal{I}_{\mathrm{b}}(\omega)&=\frac{(\kappa+1)^{1/\kappa}}{\kappa}\,\Omega^{\frac{2}{\kappa}+1}(1-\nu^2)^{\frac{1}{\kappa}-\frac{1}{2}}\left[\nu\,\Sigma\!\left(\frac{1}{\kappa},\nu\right)+\kappa(1-\nu^2)\,\Sigma\!\left(\frac{1}{\kappa}+1,\nu\right)\right],
  \label{eq:Ib-sigma}
\end{align}
where
\begin{equation}
  \mathcal{V}_\kappa(\nu):=\left(\frac{2}{\kappa}-1\right)\nu\,\Sigma\!\left(\frac{1}{\kappa},\nu\right)+\frac{1-\nu^2}{\kappa}\,\Sigma\!\left(\frac{1}{\kappa}+1,\nu\right).
  \label{eq:Vs-def}
\end{equation}
The integral $B_\kappa$ of Eq.~\eqref{eq:Q-Bkappa-def} satisfies
\begin{equation}
  \alpha^{\kappa+1}B_\kappa'(\omega)=-\frac{\kappa+1}{2\kappa}\,\mathcal{Q}(\omega).
  \label{eq:Bprime-identity}
\end{equation}
\end{proposition}

\begin{proof}
We insert the profile~\eqref{eq:b-explicit} into the charge $\mathcal{Q}$ of Eq.~\eqref{eq:Q-Bkappa-def} and change variables to $y=2\kappa\varepsilon x$, which gives Eq.~\eqref{eq:Q-sigma}. Differentiating this expression with respect to $\omega$ and using Eq.~\eqref{eq:Sigma-def}, we obtain Eq.~\eqref{eq:Qprime-sigma}. The same change of variables in $B_\kappa$ transforms Eq.~\eqref{eq:Ib-formula} into Eq.~\eqref{eq:Ib-sigma}.

To find $B_\kappa'$, we differentiate with respect to $\omega$ the bracket in Eq.~\eqref{eq:conserved-bracket}, which vanishes for every $\omega$. Using Eqs.~\eqref{eq:bx-red} and~\eqref{eq:etax-red}, and then integrating by parts, we obtain
\[
  b^2=\frac{1}{2}\bigl[\eta_\omega\,\partial_x(b^2)-\eta_x\,\partial_\omega(b^2)\bigr],
  \qquad
  \int_{\mathbb{R}}b^2\,dx=-\frac{1}{2}\,\partial_\omega\int_{\mathbb{R}}b^2\eta_x\,dx.
\]
By Eq.~\eqref{eq:eta-closed}, $\eta_x$ is proportional to $b^{2\kappa}$, which gives Eq.~\eqref{eq:Bprime-identity}.
\end{proof}

\begin{proof}[Proof of Theorem~\ref{thm:vk-classification}]
\emph{Part~(i).} Let $0<\kappa\le 2$. Setting $\sinh(y/2)=\sqrt{1+\nu}\,s$ in Eqs.~\eqref{eq:Sigma-def} and~\eqref{eq:Q-sigma} gives
\[
  \mathcal{Q}(\omega)
  \propto(1-\nu^2)^{\frac{1}{\kappa}-\frac{1}{2}}\,\Sigma\!\left(\frac{1}{\kappa},\nu\right)
  =2\int_0^\infty\frac{(1-\nu)^{\frac{1}{\kappa}-\frac{1}{2}}}{(1+2s^2)^{1/\kappa}\sqrt{1+(1+\nu)s^2}}\,ds,
\]
up to a positive constant independent of $\omega$. Since $\kappa\le 2$, differentiating with respect to $\nu$ under the integral sign gives $\mathcal{Q}'(\omega)<0$ on $(-\Omega,\Omega)$.

\emph{Part~(ii).} Let $\kappa>2$. By Eqs.~\eqref{eq:Qprime-sigma} and~\eqref{eq:Vs-def}, the zeros of $\mathcal{Q}'$ are the solutions of
\begin{equation}
  \frac{\Sigma\bigl(\frac{1}{\kappa}+1,\nu\bigr)}{\Sigma\bigl(\frac{1}{\kappa},\nu\bigr)}
  =(\kappa-2)\frac{\nu}{1-\nu^2}.
  \label{eq:Zkappa-crossing}
\end{equation}
The left-hand side is positive, so every solution lies in $(0,1)$. On this interval the right-hand side increases from $0$ to $\infty$, whereas the left-hand side decreases, because
\[
  \partial_\nu\!\left[\frac{\Sigma\bigl(\frac{1}{\kappa}+1,\nu\bigr)}{\Sigma\bigl(\frac{1}{\kappa},\nu\bigr)}\right]
  =\frac{\frac{1}{\kappa}\,\Sigma\bigl(\frac{1}{\kappa}+1,\nu\bigr)^2-\bigl(\frac{1}{\kappa}+1\bigr)\,\Sigma\bigl(\frac{1}{\kappa},\nu\bigr)\Sigma\bigl(\frac{1}{\kappa}+2,\nu\bigr)}{\Sigma\bigl(\frac{1}{\kappa},\nu\bigr)^2}<0
\]
by the Cauchy--Schwarz inequality $\Sigma\bigl(\frac{1}{\kappa}+1,\nu\bigr)^2<\Sigma\bigl(\frac{1}{\kappa},\nu\bigr)\Sigma\bigl(\frac{1}{\kappa}+2,\nu\bigr)$. The two sides are therefore equal at exactly one point $\nu_{\mathrm{q}}(\kappa)\in(0,1)$, with $\mathcal{Q}'<0$ for $\nu<\nu_{\mathrm{q}}$ and $\mathcal{Q}'>0$ for $\nu>\nu_{\mathrm{q}}$.

To obtain the bound~\eqref{eq:nuVK-bound}, we use that $\cosh y>1$ for $y>0$, so the left-hand side of Eq.~\eqref{eq:Zkappa-crossing} is smaller than $\frac{1}{1+\nu}$. Hence $\nu_{\mathrm{q}}(\kappa)<\frac{1}{\kappa-1}$.
\end{proof}

\begin{proof}[Proof of Theorem~\ref{thm:boost-classification}]
Differentiating Eq.~\eqref{eq:Ib-formula} and using Eq.~\eqref{eq:Bprime-identity}, we obtain
\begin{equation}
  \mathcal{I}_{\mathrm{b}}'(\omega)=\frac{\omega}{2}\,\mathcal{Q}'(\omega).
  \label{eq:Ib-derivative}
\end{equation}

For $\omega\ge 0$, the first term of Eq.~\eqref{eq:Ib-formula} is nonnegative and the second one is positive, which proves Part~(ii). For $\omega<0$, the previous proof gives $\mathcal{Q}'(\omega)<0$, so $\mathcal{I}_{\mathrm{b}}$ is strictly increasing on $(-\Omega,0)$, and it remains to find its limit as $\omega\to-\Omega$.

In this limit $b$ tends to the algebraic profile~\eqref{eq:algebraic-profile}, and $b^{2\kappa}$ remains below a constant times $(1+x^2)^{-1}$. If $\kappa\ge 2$, then $\mathcal{Q}\to\infty$ and $B_\kappa$ is bounded, so $\mathcal{I}_{\mathrm{b}}\to-\infty$. If $\kappa<2$, both integrals in Eq.~\eqref{eq:Q-Bkappa-def} tend to those of the algebraic profile~\eqref{eq:algebraic-profile}. Integrating by parts, we obtain
\begin{align*}
  \lim_{\omega\to-\Omega}\alpha^{\kappa+1}B_\kappa(\omega)
  &=\bigl(2(\kappa+1)\Omega^2\bigr)^{\frac{1}{\kappa}+1}\int_{\mathbb{R}}\frac{dx}{(1+4\kappa^2\Omega^2 x^2)^{\frac{1}{\kappa}+1}}\\
  &=(\kappa+1)\Omega\Bigl(1-\frac{\kappa}{2}\Bigr)\,2\Omega\bigl(2(\kappa+1)\Omega^2\bigr)^{1/\kappa}\int_{\mathbb{R}}\frac{dx}{(1+4\kappa^2\Omega^2 x^2)^{1/\kappa}}\\
  &=(\kappa+1)\Omega\Bigl(1-\frac{\kappa}{2}\Bigr)\lim_{\omega\to-\Omega}\mathcal{Q}(\omega),
\end{align*}
and Eq.~\eqref{eq:Ib-formula} then gives
\[
  \lim_{\omega\to-\Omega}\mathcal{I}_{\mathrm{b}}(\omega)
  =\Omega\Bigl[-\frac{1}{2}+\kappa\Bigl(1-\frac{\kappa}{2}\Bigr)\Bigr]\lim_{\omega\to-\Omega}\mathcal{Q}(\omega)
  =-\frac{\Omega}{2}(\kappa-1)^2\lim_{\omega\to-\Omega}\mathcal{Q}(\omega).
\]

For $\kappa=1$ the limit is zero, so $\mathcal{I}_{\mathrm{b}}>0$ on $(-\Omega,\Omega)$, which proves Part~(i). For $\kappa\neq 1$ the limit is negative and $\mathcal{I}_{\mathrm{b}}(0)>0$, so $\mathcal{I}_{\mathrm{b}}$ has exactly one zero in $(-\Omega,0)$. By Eq.~\eqref{eq:Ib-sigma}, the corresponding value $\nu_{\mathrm{b}}(\kappa)$ does not depend on $\Gamma$, which proves Part~(iii).
\end{proof}

%%--------------------------------------------------------------------
\section{Lyapunov--Schmidt Reduction and Splitting Laws}
\label{app:ls}
%%--------------------------------------------------------------------

This appendix proves Lemma~\ref{lem:parity-symmetry} and Theorems~\ref{thm:ls-reduction} and~\ref{thm:splitting-laws}.

\begin{proof}[Proof of Lemma~\ref{lem:parity-symmetry}]
From Eq.~\eqref{eq:Spar-def}, $S_{\mathrm{par}}$ is unitary and satisfies $S_{\mathrm{par}}^2=I$ and $S_{\mathrm{par}}^\dagger=S_{\mathrm{par}}$. For $x_0=0$, the diagonal blocks $\mathcal{C}$ and $\mathcal{B}$ of $\mathbb{H}$ in Eq.~\eqref{eq:symplectic-evolution} are even in $x$, whereas $\gamma^5\partial_x$ and $\mathcal{A}$ are odd. Direct block multiplication with Eq.~\eqref{eq:Spar-def} then gives $S_{\mathrm{par}}\mathbb{H}=\mathbb{H}S_{\mathrm{par}}$ and $S_{\mathrm{par}}\mathbb{J}=-\mathbb{J}S_{\mathrm{par}}$, and therefore
\[
  S_{\mathrm{par}}\mathcal{L}=-S_{\mathrm{par}}\mathbb{J}\mathbb{H}=\mathbb{J}\mathbb{H}S_{\mathrm{par}}=-\mathcal{L}S_{\mathrm{par}}.
\]

The spectrum of $\mathcal{L}$ is symmetric under complex conjugation, because $\mathcal{L}$ has real coefficients. It is also symmetric under $\lambda\mapsto-\lambda$, because
\[
  S_{\mathrm{par}}(\mathcal{L}-\lambda I)S_{\mathrm{par}}^{-1}=-(\mathcal{L}+\lambda I).
\]
Both symmetries together give the quartets $\{\pm\lambda,\pm\lambda^*\}$.
\end{proof}

Before proving Theorem~\ref{thm:ls-reduction}, we record how $\mathbb{H}$ and $\mathbb{J}$ act on even and odd functions. This is why the reduced equations depend on $\lambda$ only through $\lambda^2$. We decompose
\[
  L^2(\mathbb{R};\mathbb{C}^4)=X_+\oplus X_-
\]
into the $\pm 1$ eigenspaces of $S_{\mathrm{par}}$, which are orthogonal to each other. Proposition~\ref{prop:jordan-chain} and Theorem~\ref{thm:adjoint-kernel-explicit} give
\[
  \Phi_g,\Phi_x,\Psi_g^\dagger,\Psi_x^\dagger\in X_+,
  \qquad
  \Phi_\omega,\Phi_{\mathrm{b}}\in X_-.
\]
By Lemma~\ref{lem:parity-symmetry}, $\mathbb{H}$ preserves $X_+$ and $X_-$, and $\mathbb{J}$ exchanges them. Since $\ker\mathbb{H}$ and $\ker\mathbb{H}^\dagger$ are contained in $X_+$, every function in $X_-$ is orthogonal to both kernels, and in particular $X_-\subset\mathrm{ran}\,\mathbb{H}$.

By Theorem~\ref{thm:completeness}, $\mathbb{H}$ is a bijection from the functions of $H^1(\mathbb{R};\mathbb{C}^4)$ orthogonal to $\ker\mathbb{H}$ onto $\mathrm{ran}\,\mathbb{H}$. Its inverse $\mathbb{H}^{-1}$ is bounded, and it also preserves $X_+$ and $X_-$, because $S_{\mathrm{par}}$ commutes with $\mathbb{H}$ and leaves $\ker\mathbb{H}$ invariant. We then define the bounded operator
\[
  \mathbb{T}:=\mathbb{H}^{-1}\Pi^\perp\mathbb{J}.
\]

\begin{proof}[Proof of Theorem~\ref{thm:ls-reduction}]
We split an eigenfunction associated with the eigenvalue $\lambda$ as
\[
  \Phi=\Phi_0+\xi,
  \qquad
  \Phi_0=c_1\Phi_g+c_2\Phi_x\in\ker\mathbb{H},
\]
with $\xi$ orthogonal to $\ker\mathbb{H}$. The spectral problem becomes $\mathbb{H}\xi=\lambda\mathbb{J}(\Phi_0+\xi)$. We apply $\mathbb{H}^{-1}\Pi^\perp$ to both sides and require the right-hand side to be orthogonal to $\ker\mathbb{H}^\dagger$. This gives the equivalent system
\[
  (I-\lambda\mathbb{T})\xi=\lambda\mathbb{T}\Phi_0,
  \qquad
  \langle\Psi_g^\dagger,\mathbb{J}(\Phi_0+\xi)\rangle_{L^2}
  =\langle\Psi_x^\dagger,\mathbb{J}(\Phi_0+\xi)\rangle_{L^2}=0.
\]

By Theorem~\ref{thm:soliton}, Remark~\ref{rem:regularity-linearized}, and Theorem~\ref{thm:completeness}, $\mathbb{H}(\omega)$ forms a smooth family of Fredholm operators of index zero whose kernel and cokernel bases vary smoothly with $\omega\in(-\Omega,\Omega)$. We choose $\delta_0>0$ and
\[
  \lambda_0<\inf_{|\omega-\omega_0|\le\delta_0}\|\mathbb{T}(\omega)\|^{-1}.
\]
Then the operator $I-\lambda\mathbb{T}$ is invertible for all $|\lambda|<\lambda_0$ and $|\omega-\omega_0|\le\delta_0$, and the first equation has the unique solution
\[
  \xi=\sum_{n=1}^\infty\lambda^n\mathbb{T}^n\Phi_0.
\]
In particular, $\Phi_0=0$ gives $\xi=0$, so $\lambda\neq 0$ is an eigenvalue if and only if the other two equations hold for some $\mathbf{c}=(c_1,c_2)^T\neq\mathbf{0}$.

The parity decomposition determines how $\mathbb{T}$ acts on $X_+$ and $X_-$.
\begin{itemize}
  \item If $f\in X_+$, then $\mathbb{J}f\in X_-\subset\mathrm{ran}\,\mathbb{H}$. Hence $\Pi^\perp\mathbb{J}f=\mathbb{J}f$, and $\mathbb{T}f=\mathbb{H}^{-1}\mathbb{J}f\in X_-$.
  \item If $f\in X_-$, then $\mathbb{J}f\in X_+$. Since $\ker\mathbb{H}^\dagger\subset X_+$, also $\Pi^\perp\mathbb{J}f\in X_+$, and $\mathbb{T}f=\mathbb{H}^{-1}\Pi^\perp\mathbb{J}f\in X_+$.
\end{itemize}
Thus the odd powers of $\mathbb{T}$ exchange $X_+$ and $X_-$, while the even powers preserve them. Because $\Phi_0\in X_+$, we have $\mathbb{T}^{2k}\Phi_0\in X_+$ and hence $\mathbb{J}\mathbb{T}^{2k}\Phi_0\in X_-$, so that
\[
  \langle\Psi_g^\dagger,\mathbb{J}\mathbb{T}^{2k}\Phi_0\rangle_{L^2}
  =\langle\Psi_x^\dagger,\mathbb{J}\mathbb{T}^{2k}\Phi_0\rangle_{L^2}=0
  \qquad (k\ge 0).
\]
Hence the even powers of $\lambda$ vanish when we insert the series for $\xi$ into the last two equations, and only the odd powers remain. Dividing by $\lambda\neq 0$ gives Eq.~\eqref{eq:LS-matrix-series}, which contains only powers of $\lambda^2$.

It remains to identify the first two coefficients. For $M^{(0)}$, Proposition~\ref{prop:jordan-chain} gives $\mathbb{H}\Phi_\omega=\mathbb{J}\Phi_g$ and $\mathbb{H}\Phi_{\mathrm{b}}=\mathbb{J}\Phi_x$. Since $\Phi_\omega,\Phi_{\mathrm{b}}\in X_-$ are orthogonal to $\ker\mathbb{H}$, we have
\[
  \mathbb{T}\Phi_g=\Phi_\omega,
  \qquad
  \mathbb{T}\Phi_x=\Phi_{\mathrm{b}},
\]
and therefore $M^{(0)}(\omega)=M_{\mathrm{VK}}(\omega)$.

For $M^{(1)}$, we apply $\mathbb{T}$ twice more. The functions
\[
  \Xi_g=\mathbb{T}\Phi_\omega,
  \qquad
  \Xi_x=\mathbb{T}\Phi_{\mathrm{b}}
\]
are orthogonal to $\ker\mathbb{H}$ and solve the first equations in Eq.~\eqref{eq:auxiliary-chain}. They belong to $X_+$, so $\mathbb{J}\Xi_g$ and $\mathbb{J}\Xi_x$ belong to $\mathrm{ran}\,\mathbb{H}$, and the functions
\[
  \Upsilon_g=\mathbb{T}\Xi_g=\mathbb{T}^3\Phi_g,
  \qquad
  \Upsilon_x=\mathbb{T}\Xi_x=\mathbb{T}^3\Phi_x
\]
solve the second ones. These solutions are unique, because $\mathbb{H}$ is injective on the functions orthogonal to $\ker\mathbb{H}$. This gives Eq.~\eqref{eq:M1-def}.

Finally, we expand the determinant of $M_{\mathrm{VK}}+\lambda^2M^{(1)}+O(\lambda^4)$ to first order in $\lambda^2$, which results in Eq.~\eqref{eq:scalar-bifurcation}.
\end{proof}

\begin{proof}[Proof of Theorem~\ref{thm:splitting-laws}]
\emph{Part~(i).} By Theorem~\ref{thm:boost-classification}(ii), $\mathcal{I}_{\mathrm{b}}(\omega_{\mathrm{q}})>0$. By Eqs.~\eqref{eq:Qprime-sigma} and~\eqref{eq:Vs-def}, $\mathcal{Q}'$ is a positive factor times the right-hand side of Eq.~\eqref{eq:Zkappa-crossing} minus its left-hand side. This difference is zero at $\nu_{\mathrm{q}}$, and the proof of Theorem~\ref{thm:vk-classification} shows that its derivative is positive on $(0,1)$. Hence $\mathcal{Q}''(\omega_{\mathrm{q}})>0$.

From now on all the coefficients are evaluated at $\omega_{\mathrm{q}}$. By Eqs.~\eqref{eq:MVK-def},~\eqref{eq:MVK-explicit}, and~\eqref{eq:Phieff-def}, the function $\mathbb{J}\Phi_{\mathrm{eff}}$ is orthogonal to $\Psi_g^\dagger$ (since $\mathcal{Q}'=0$) and to $\Psi_x^\dagger$ (by the choice of $\Phi_{\mathrm{eff}}$), which implies that it belongs to $\mathrm{ran}\,\mathbb{H}$ and that $\Pi^\perp\mathbb{J}\Phi_{\mathrm{eff}}=\mathbb{J}\Phi_{\mathrm{eff}}$. Comparing Eq.~\eqref{eq:VK-chain-3} with the auxiliary system~\eqref{eq:auxiliary-chain} then gives, by linearity,
\[
  \Phi_2^{\mathrm{q}}=\Xi_g-\frac{m_{21}}{\mathcal{I}_{\mathrm{b}}}\,\Xi_x,
  \qquad
  \Phi_3^{\mathrm{q}}=\Upsilon_g-\frac{m_{21}}{\mathcal{I}_{\mathrm{b}}}\,\Upsilon_x.
\]
Since $\mathbb{H}$, $\mathbb{J}$, and $\Phi_{\mathrm{eff}}$ are real, these solutions are real. Inserting $\Phi_3^{\mathrm{q}}$ into $D_{\mathrm{q}}=-\langle\Psi_g^\dagger,\mathbb{J}\Phi_3^{\mathrm{q}}\rangle_{L^2}$ from Theorem~\ref{thm:splitting-laws}(i) and using the entries of $M^{(1)}$ in Eq.~\eqref{eq:M1-def}, we obtain
\[
  D_{\mathrm{q}}=-\mu_{11}+\frac{m_{21}}{\mathcal{I}_{\mathrm{b}}}\,\mu_{12}.
\]
Since $\mathcal{Q}'=0$, differentiating the bifurcation equation~\eqref{eq:scalar-bifurcation} at $(\omega_{\mathrm{q}},0)$ gives
\[
  \partial_\omega F=\frac{1}{2}\mathcal{Q}''\,\mathcal{I}_{\mathrm{b}},
  \qquad
  \partial_{\lambda^2} F=\mathcal{I}_{\mathrm{b}}\,\mu_{11}-m_{21}\,\mu_{12}=-\mathcal{I}_{\mathrm{b}}\,D_{\mathrm{q}}.
\]
If $D_{\mathrm{q}}\neq 0$, the implicit function theorem gives a unique smooth solution $\lambda^2(\omega)$ of $F(\omega,\lambda^2)=0$ near $(\omega_{\mathrm{q}},0)$, with
\[
  (\lambda^2)'(\omega_{\mathrm{q}})=\frac{\mathcal{Q}''}{2D_{\mathrm{q}}}.
\]
This proves Eq.~\eqref{eq:VK-splitting}.

\emph{Part~(ii).} The argument is the same, with the roles of $\mathcal{Q}'$ and $\mathcal{I}_{\mathrm{b}}$ exchanged. Since $\omega_{\mathrm{b}}<0$, Theorem~\ref{thm:vk-classification} and its proof give $\mathcal{Q}'(\omega_{\mathrm{b}})<0$, and Eq.~\eqref{eq:Ib-derivative} then gives $\mathcal{I}_{\mathrm{b}}'(\omega_{\mathrm{b}})>0$.

The coefficients are now evaluated at $\omega_{\mathrm{b}}$. By Eqs.~\eqref{eq:MVK-def} and~\eqref{eq:MVK-explicit}, $\mathbb{J}\Phi_{\mathrm{b}}$ is orthogonal to $\Psi_g^\dagger$ and, since $\mathcal{I}_{\mathrm{b}}=0$, also to $\Psi_x^\dagger$. Hence $\Pi^\perp\mathbb{J}\Phi_{\mathrm{b}}=\mathbb{J}\Phi_{\mathrm{b}}$, and comparing Eq.~\eqref{eq:boost-chain-3} with Eq.~\eqref{eq:auxiliary-chain} gives $\Phi_2^{\mathrm{b}}=\Xi_x$ and $\Phi_3^{\mathrm{b}}=\Upsilon_x$. Inserting $\Psi_{\mathrm{eff}}^\dagger$ from Eq.~\eqref{eq:Db-def} and $\Phi_3^{\mathrm{b}}=\Upsilon_x$ into $D_{\mathrm{b}}=\langle\Psi_{\mathrm{eff}}^\dagger,\mathbb{J}\Phi_3^{\mathrm{b}}\rangle_{L^2}$ from Theorem~\ref{thm:splitting-laws}(ii), and using Eq.~\eqref{eq:M1-def}, we obtain
\[
  D_{\mathrm{b}}=\mu_{22}-\frac{2m_{21}}{\mathcal{Q}'}\,\mu_{12}.
\]
Since $\mathcal{I}_{\mathrm{b}}=0$, differentiating Eq.~\eqref{eq:scalar-bifurcation} at $(\omega_{\mathrm{b}},0)$ gives
\[
  \partial_\omega F=\frac{1}{2}\mathcal{Q}'\,\mathcal{I}_{\mathrm{b}}',
  \qquad
  \partial_{\lambda^2} F=-m_{21}\,\mu_{12}+\frac{1}{2}\mathcal{Q}'\,\mu_{22}=\frac{1}{2}\mathcal{Q}'\,D_{\mathrm{b}}.
\]
If $D_{\mathrm{b}}\neq 0$, the implicit function theorem gives a unique smooth solution near $(\omega_{\mathrm{b}},0)$, with
\[
  (\lambda^2)'(\omega_{\mathrm{b}})=-\frac{\mathcal{I}_{\mathrm{b}}'}{D_{\mathrm{b}}},
\]
which proves Eq.~\eqref{eq:boost-splitting}.
\end{proof}

%%--------------------------------------------------------------------
\bibliographystyle{pt_extended_thirring}
\bibliography{pt_extended_thirring}

\end{document}